\documentclass[11pt,reqno]{amsart}
\usepackage{amsmath,amssymb,amsthm}
\usepackage[dvipsnames]{xcolor}
\usepackage{graphicx}
\usepackage{fancyvrb}
\usepackage{array}
\usepackage{comment}
\usepackage{tikz}
\usepackage[colorlinks=true,linkcolor=blue,citecolor=blue]{hyperref}
\usepackage[margin=1.15in]{geometry}

\newtheorem{theorem}{Theorem}
\newtheorem{proposition}[theorem]{Proposition}

\theoremstyle{definition}
\newtheorem{definition}[theorem]{Definition}
\newtheorem{remark}[theorem]{Remark}

\newtheorem{assumption}[theorem]{Assumption}

\newtheorem*{theoremC}{Theorem C}

\DeclareMathOperator{\Vol}{Vol}
\newcommand{\R}{\mathbb{R}}
\newcommand{\Z}{\mathbb{Z}}
\newcommand{\Nat}{\mathbb{N}}
\newcommand{\vx}{\vec{x}}
\newcommand{\vk}{\vec{k}}
\newcommand{\va}{\vec{a}}
\newcommand{\vq}{\vec{q}}
\newcommand{\vv}{\vec{v}}
\newcommand{\vW}{\vec{W}}
\newcommand{\Lap}[0]{\mathcal{L}}
\newcommand{\Four}[0]{\mathcal{F}}
\newcommand{\exhead}[1]{\par\smallskip\noindent\textbf{#1}\ }

\title{Extended Body Propagators II: A Novel Measure for SU(N) and Other Theories}
\author{Rory O'Dwyer}
\address{Department of Physics, Stanford University}

\begin{document}

\begin{abstract}
In \cite{odwyer2023geometric}, \cite{odwyer2023relativistic}, and \cite{odwyer2026extendedbodypropagators} the author gave an interpretation of the Polyakov propagator as the characteristic function of a measure over continuum manifolds, fully rigorous in one dimension. \cite{odwyer2026extendedbodypropagators} contained exact equivalences between a measure over tubular surfaces and the 2-string correlator, alongside a short, fully algebraic, proof of the 1D measure equivalence. These measures, at low entropy, concentrate paths about minimal surfaces; this paper demonstrates that several families of well-known theories have amplitudes which are exactly sums over identified minimal or extremal surfaces, in spaces with compactified dimensions, in the form this measure takes at low entropy. The most important of these is large $N$ lattice $SU(N)$ and $U(N)$ Yang--Mills theory: in two dimensions at every coupling and in its continuum limit, and in every dimension at strong coupling, where the Wilson loop is a sum over discrete skeletons of plaquettes, each dressed by one sheet of the measure. We aim to compare to the work of Cao, Park, and Sheffield \cite{cao2025random} and derive the Wilson loop expectation as the expectation of a signed random variable w.r.t. a novel surface measure-theoretic interpretation of Wilson line propagators. The measure is defined at finite resolution at every tension, including the entropic regime; its limits, and the uniqueness of its continuation from high tension, are left open. In these examples the weights are read from each theory's exact answer rather than derived from the measure, though in the continuum limit of two-dimensional $SU(N)$ they arise from pinches of surfaces in the measure.

\end{abstract}

\maketitle

\section{Introduction}

In \cite{odwyer2023relativistic}, \cite{odwyer2023geometric} and \cite{odwyer2026extendedbodypropagators}, the author demonstrated that the continuum multinomial measure, a measure defined over arbitrary embedded manifolds over spaces that foliate $\R^{d}$, was well-defined. Importantly, he pointed out its property that a.e. element of its domain was rectifiable. This allowed it to be a rigorous definition of the Polyakov measure. In terms of the history of the continuum multinomial coefficient, it was noted first as a mathematical curiosity by Feynman. He used it to define a rigorous path-based description of the $1+1$ Dirac propagator \cite[Problem~2-6]{feynman_hibbs_styer_2017}. Generalizing this path-based picture for the Dirac propagator was of great mathematical interest \cite{gersch1981feynman,jacobson1984quantum,gaveau1984relativistic,jacobson1985feynman,ordmckeon1993dirac,kauffman1996discrete,skopenkov2022feynman}, though an insufficient mathematical framework existed to carry this program forward to completion. Cano and Diaz independently discovered the measure and described it as the analogue of the binomial coefficient \cite{continuousbin}. A connection of the object to the heat kernel, through the Goldstein--Kac telegraph process, was demonstrated by Wakhare and Vignat \cite{wakhare2019continuous}, though a connection to the earlier checkerboard model was not established. This object was generalized to the setting of multinomial coefficients by Wakhare, Vignat, Le, and Robins \cite{continuouslatticepath} and to Young diagrams by D\'iaz \cite{diaz2025young}. The development of the continuum multinomial coefficient allowed sufficient mathematical infrastructure for the author to demonstrate an equivalence of the measure to the Polyakov two-point propagator in arbitrary dimension in \cite{odwyer2023relativistic}, though a clearer proof is contained in \cite{odwyer2026extendedbodypropagators}. The author demonstrated that the same measure immediately extended to arbitrary-dimensional scalar interactive QFTs and $1+1$ interacting fermionic QFTs in \cite{odwyer2023geometric}, and later for theories of extended bodies in \cite{odwyer2026extendedbodypropagators}. A clearer proof of the fermionic result in arbitrary dimension will be contained in this document.

\quad In \cite{odwyer2026extendedbodypropagators}, the author defined the measure in what he feels is a very generic setting, i.e. a measure over general rectifiable possibly mixed-dimension simplicial complexes. The author believes that this measure is novel, and for pure 2 simplices it provides an exact realization of the high-tension two-string propagator of Ansoldi et al.\ \cite{Ansoldi_1996} on the flat sector, as well as a realization of the JT gravity propagator \cite{Stanford_2022} and conventional string-theoretic two-string propagator \cite{Erbin_2019} in $D=4$. It should be remarked that the Young diagram measure devised by D\'iaz \cite{diaz2025young} could also be observed as a 2d extended body measure; the author believes it could be an analogue of the Polyakov measure for string membranes over $l_{1}$ surfaces. In this work, the author will demonstrate that this measure gives the amplitudes of several gauge and string theories, importantly $SU(N)$ at large N. At large $N$ and strong coupling, the surface sums of Borga, Cao, and Shogren-Knaak \cite{borga2024surface}, in the framework of Cao, Park, and Sheffield \cite{cao2025random}, are shown to be sums over discrete skeletons, each dressed by one sheet of the measure; the measure is defined at finite resolution at every tension, including the high entropy regime, though its limits there are not established. This, and the relationships between particle spectra and minimal surfaces in compactified geometries which the measure organises, suggest it as a framework for the Yang--Mills existence and mass gap problem \cite{jaffe2006quantum}; Section~\ref{sec:clay} states what is and is not shown. The author will also demonstrate an exact equivalence between higher-dimensional simplicial complex theories and a well-defined high p-brane theory: for hypersurfaces, the measure over $p$-dimensional simplicial complexes provides a realization of the high-tension quenched minisuperspace $p$-brane propagator of Ansoldi et al.\ \cite{Ansoldi_2001}, in the same sense in which pure 2 simplices realize the two-string propagator.

\subsection{Provenance}

The author believes it is important to describe precisely what portion of this piece corresponds to a contribution from AI and what corresponds to a contribution from the author's own observations. The author had a correspondence with Sourav Chatterjee many years ago, prior to the advent of powerful AI models, about how this 2d measure could realize large N $SU(N)$ theory. The proof of this was too immature to be convincing. The author has many drafts of original documents (with no AI computations) demonstrating how measure wrappings around compactified dimensions (or minimal surfaces in compactified directions) can directly compute the K\"all\'en--Lehmann spectrum of an interacting theory. In this regard, the author believes that most of the important work with this novel measure was established by humans (from \cite{feynman_hibbs_styer_2017}, \cite{continuousbin}, \cite{continuouslatticepath},\cite{odwyer2023relativistic},\cite{odwyer2023geometric}, \cite{tHooft:1973alw}, \cite{cao2025random}, \cite{chatterjee2019rigorous}, \cite{odwyer2026extendedbodypropagators}). All the intuition about how this problem would work was established by humans. Anthropic's Claude Opus 5.5 model, however, was used to survey all families of Spin theories looking for where the Fisk distribution of the author's work could be found, and was used to form cleaner (though not initial) proofs of the intuitions. Unlike all of the author's earlier work, some of the precise equivalences found in this document (with the exception of $SU(N)$ Wilson line expression, the interacting string stitching kernel, and the fermionic propagator) originated wholly from Claude. That is, the case-by-case analysis of models, which are examples of the geometric framework of this measure, was found by AI.

\subsection{Extended Body Propagators}\label{sec:ebp}

In this section, we will describe three wholly disparate extended body QFTs that all seem to
emerge from the same random variable over extended body volumes. First, we state the original
heuristic of Polyakov \cite{gaugestring}. Let $p<d\in\Nat$, let $C_{1}$ and $C_{2}$ be disjoint
$(p-1)$-dimensional manifolds in $\R^{d}$, and let
$\Omega=\{\partial M=C_{1}\sqcup C_{2}\mid M\text{ is a }p\text{-dimensional manifold in }\R^{d}\}$.
Then the heuristic Polyakov path integral between $C_{1}$ and $C_{2}$ is given in
Equation~\eqref{eq:polyakov}.
\begin{equation}\label{eq:polyakov}
\sum_{M\in\Omega}e^{iT\mu(M)}
\end{equation}
In Equation~\eqref{eq:polyakov}, $\mu(M)=\mathcal{H}^{p}(M)$ is the $p$-dimensional Hausdorff measure
of $M$, that is, the volume induced on $M$ by the ambient Euclidean metric, and $T$ is a real-valued
parameter known as the ``brane tension''. From Equation~\eqref{eq:polyakov}, one may immediately
understand the Polyakov path integral to be the characteristic function of the measure of a
manifold-valued random variable. At $p=1$, $\Omega$ is a set of paths between two points, $\mu(M)$ is
the length $L$ of the path, and the role of $T$ is played by the mass $m$; Theorem C of
Section~\ref{sec:cm} is the rigorous form of Equation~\eqref{eq:polyakov} in that case, with the Laplace
transform of the Euclidean setting in place of the Fourier transform. Let us now restrict ourselves to the
setting where $C_{1}$ and $C_{2}$ are one-manifolds. We will motivate what probability density
function (pdf) should be carried by the random area in order to replicate the Polyakov path integral.
We do this through introducing the integral in multiple physics applications. Consider the three
seemingly distinct ``string'' propagators devised by Ansoldi et al.\ \cite{Ansoldi_1996}, Erbin et al.\
\cite{Erbin_2019}, and Stanford et al.\ \cite{Stanford_2022} respectively in Equation~\eqref{eq:three}.
\begin{equation}\label{eq:three}
\int_{0}^{\infty}dW\,e^{-\frac{im^{2}W}{2}}\Big(\frac{m^{2}}{2i\pi W}\Big)^{\frac32}
e^{\frac{im^{2}b}{4W}},\qquad
\sqrt{\vk^{2}-|s|T},\qquad
\int ds\,\frac{s}{2\pi^{2}}\sinh(2\pi s)\,e^{-\beta\frac{s^{2}}{2}}
\end{equation}
It is beyond the scope of this work to delve into the parameters of Equation~\eqref{eq:three}; they
are fixed in \cite{odwyer2026extendedbodypropagators}. We must stress, however,
that the three expressions arise in completely different settings as a realization of the Polyakov path
integral. They also all correspond to the characteristic or moment generating functions of a random
variable with the pdf given in Equation~\eqref{eq:fisk} (this is demonstrated in
\cite{odwyer2026extendedbodypropagators}).
\begin{equation}\label{eq:fisk}
f(A)=C\,\frac{A}{(\alpha^{2}+A^{2})^{2}}\,\mathbf{1}_{A>0}
\end{equation}
Equation~\eqref{eq:fisk} is the density of the Fisk, or log--logistic, law of shape parameter $2$ and
scale parameter $\alpha$; we will call it the Fisk density throughout, and we normalise it in
Section~\ref{sec:fisklaw}. The scale $\alpha$ is not free: it is fixed by the boundary data, and for the
measure of this paper it is the area $\mu_{\min}$ of the minimal surface spanning them, short of the
step isolated in Section~\ref{sec:reduction}.

The plan of the paper is as follows. Section~\ref{sec:cm} quotes the one dimensional measure and sets
down the extended body measure explicitly (Definition~\ref{def:measure}), together with the dictionary
between the two. Section~\ref{sec:prior} states, without proof, the results of
\cite{odwyer2026extendedbodypropagators} which are used below. Section~\ref{sec:heuristic} states the
heuristic on which the rest of the paper rests: that Equation~\eqref{eq:polyakov} is to be read as a sum over
minimal surfaces, each carrying a sum over the deformations away from it, that the weights count the minimal
surfaces expected at a given geometry, and that the Fisk law captures the deformations. It shows how the sine
transform of the Fisk law arises from the Fourier transform of Equation~\eqref{eq:polyakov}, that the result
is the Euclidean weight $e^{-T\mu_{\min}}$ of a single minimal sheet, and how the sum over a target with
compactified dimensions becomes a sum over the minimal surfaces of its wrapping classes.
Section~\ref{sec:examples} lists the theories for which this sum has been found to be exact, beginning with
$SU(N)$ and $U(N)$ Yang--Mills theory, and for each writes the Fisk measure into the theory step by step.
Section~\ref{sec:discussion} concludes with the relationship between the resulting sums over minimal surfaces
and the mass gap.

\section{The Continuum Multinomial Measure Over Simplicial Complexes And Its Relation To Minimal Surfaces}\label{sec:cm}

This section records, without proof, the one dimensional results of \cite{odwyer2023geometric},
\cite{odwyer2023relativistic} and \cite{odwyer2026extendedbodypropagators} from which the extended body
measure is built, and then sets that measure down.

As defined by Cano and Diaz in \cite{continuousbin}, and later generalized by Wakhare, Vignat, Le,
and Robins in \cite{continuouslatticepath}, we consider the continuous multinomial coefficient in
Equation~\eqref{eq:cm} for $l$ variables. Let $\{x_{i}\}_{i=1}^{l}\subset\R_{+}$, let $\mu$
denote the Lebesgue measure on $\R^{n}$ \cite{folland}, and for $l,N\in\Nat$ denote by
$D(N,l)$ the set of words of length $N$ drawn from $l$ distinct letters in which adjacent
letters are distinct \cite{continuouslatticepath}. This set is referred to in the combinatorics literature as
the set of Smirnov words. Furthermore let $c\in D(n,l)$, let $\{c_{k}\}_{k=1}^{n}$ denote the
letters of our Smirnov word and let $n$ denote its length, taking elements among some
collection of $l$ dimensional vectors, let $\{e_{k}\}_{k=1}^{l}$ denote these vectors, and let
$\{\eta_{k}\}_{k=1}^{l}$ denote the multiplicity of direction $c_{k}$. Note that $k$ runs from
$1$ to $n$ to denote order; there are only $l$ distinct letters while there are $n$ letters
total. Where the two indices must be distinguished we reserve $l$ for the number of
directions and $d$ for the dimension of the ambient space. Consider the partial ordering
imposed on $\R^{d}$ such that $\vx\le\vec{y}$ iff $\vec{y}-\vx\in\R^{d}_{+}$. Then, we define
the path polytope $P(\vq,c)$ in Equation~\eqref{eq:polytope} for $\vq\in\R^{d}_{+}$.
\begin{equation}\label{eq:polytope}
P(\vq,c)=\Big\{(\lambda_{1},\dots,\lambda_{n})\in\R^{n}_{+}\ \Big|\
\sum_{k=1}^{n}\lambda_{k}e_{c_{k}}\le\vq\Big\}
\end{equation}
This obtains the definition of the continuum multinomial for $\{x_{i}\}_{i=1}^{l}\subset\R$ in
Equation~\eqref{eq:cm}:
\begin{equation}\label{eq:cm}
\binom{\sum x_{i}}{x_{1},x_{2},\dots,x_{l}}=\sum_{n=0}^{\infty}\sum_{c\in D(n,l)}
\mu\big(P(\vq,c)\big),\qquad \vq=\sum x_{i}e_{i}
\end{equation}
One may alter the path polytope of Equation~\eqref{eq:polytope} such that each path
necessarily terminates in $\vq$ (by substituting $\le$ with $=$). This would lead, in
Equation~\eqref{eq:cm}, to another convergent and integrable function described in
\cite{continuouslatticepath}; we will denote this object with the superscript \emph{thin}.

The direction set $\{\hat{e}_{i}\}_{i=1}^{l}$ implicit in Equation~\eqref{eq:polytope} is one
instance of a structure that recurs throughout the companion work. The companion result
quoted below replaces it by a large set of directions equidistributed on a sphere. We
therefore fix the following language once and for all, and phrase the rest of this section in
it.

\begin{definition}[Direction system]\label{def:dirsys}
A \textbf{direction system} is a finite set $A\subset S^{d-1}$. Its lift is
$\hat{A}=\{(\va,1)\mid\va\in A\}\subset\R^{d}\times\R$, where the last coordinate is written
$\ell$ and called the length coordinate. The step cone of $A$ is
\[
C_{A}=\Big\{\sum_{\va\in A}v_{\va}(\va,1)\ \Big|\ v_{\va}\ge0\Big\}\subset\R^{d}\times\R,
\]
and we write $u\le_{A}w$ if and only if $w-u\in C_{A}$. A path is $A$-monotonic at spacing
$\epsilon$ if it is piecewise linear with every step in $\epsilon\hat{A}$. We call $A$
isotropic if it satisfies the two conditions of Equation~\eqref{eq:isotropy} below.
\end{definition}

The continuum multinomial generalises to arbitrary-dimensional scalar settings the weighting of paths in
the Feynman checkerboard model of the $1+1$d Dirac propagator \cite{feynman_hibbs_styer_2017}. Its
relationship to the propagator is through derivatives of the uniform distribution on the sphere.
For each $p\in\Nat$, consider a choice of $p$ rays in $\R^{d}$ whose directions
are equidistributed along $S^{d-1}$. Let $A_{p}$ denote the unit vectors along these rays,
that is, the points at which these rays intersect $S^{d-1}$. Furthermore, let
$\{\va_{i}\}_{i=1}^{p}$ denote an indexing of these vectors. We require in addition that
$A_{p}$ satisfy the two exact conditions
\begin{equation}\label{eq:isotropy}
\sum_{j=1}^{p}(\vk*\va_{j})^{n}=0\ \text{ for every odd }n\text{ and every }\vk\in\R^{d},
\qquad
\sum_{j=1}^{p}(\vk*\va_{j})^{2}=\frac{p}{d}|\vk|^{2}\ \text{ for every }\vk\in\R^{d}.
\end{equation}
Both hold, for instance, if one takes $\frac{p}{2d}$ copies of an orthonormal basis of $\R^{d}$, each
rotated arbitrarily, together with the negatives of all of those vectors.

\begin{theoremC}
Let $G(m,\vx)$ denote the solution to the Klein--Gordon propagator in Euclidean dimension
$d$, that is, the kernel of $(-\Delta+m^{2})^{-1}$ on $\R^{d}$, given explicitly by
$G(m,\vx)=(2\pi)^{-d/2}(m/|\vx|_{2})^{\frac{d}{2}-1}K_{\frac{d}{2}-1}(m|\vx|_{2})$ for
$\vx\ne0$. Let $\{A_{p}\}_{p}$ be isotropic direction systems in the sense of
Definition~\ref{def:dirsys}, with $\{\va_{j}\}_{j=1}^{p}$ an indexing of $A_{p}$. Then,
pointwise for $\vx\ne0$,
\begin{equation}\label{eq:thmC}
\begin{split}
G(m,\vx)=\lim_{p\to\infty}\frac{1}{dm^{2}p^{2}}\prod_{j=1}^{p}
\Big(m\big(p-1+\tfrac{1}{dp}\big)+\va_{j}*\nabla\Big)\times\\
\int_{\R^{p}_{+}}e^{-m(p-1+\frac{1}{dp})\sum_{j}v_{j}}
\binom{m\sum_{j}v_{j}}{mv_{1},\dots,mv_{p}}
\delta\Big(\vx-\sum_{j=1}^{p}v_{j}\va_{j}\Big)\,d\vv.
\end{split}
\end{equation}
\end{theoremC}

Theorem C is proved in \cite{odwyer2026extendedbodypropagators}. It is the rigorous form of
Equation~\eqref{eq:polyakov} at $p=1$: a measure of rectifiable paths, from whose length the propagator is a
transform to the mass.

\subsection{Notation}\label{sec:notation}
The following symbols are fixed for the remainder of the paper. Throughout, $d$ is the
dimension of the ambient Euclidean space, $m$ is a mass, $\vx$ is a displacement and
$r=|\vx|_{2}$, $L$ is the length of a path, $A$ is the area of a surface, $T$ is the brane
tension, $\alpha$ is the scale parameter of a Fisk law, $\nu=\frac{d}{2}-1$ is the Macdonald index, and
$b$ is the areal invariant of a pair of boundary loops defined in Equation~\eqref{eq:stokes}. We write
$\Four|^{T}_{A}$ for the Fourier transform carrying the variable $A$ to the variable $T$ and
$\Lap|^{m}_{L}$ for the Laplace transform carrying $L$ to $m$. The letter $\mu$ denotes the Lebesgue
measure in Equation~\eqref{eq:cm} and the area functional, with its minimum $\mu_{\min}$, everywhere else;
the ambient statement determines the reading.

\subsection{The Length Measure and its Reflection}\label{sec:reflection}
For $\nu\in\R$ write
\begin{equation}\label{eq:rho}
\rho^{\nu}_{L}(\vx)=(L^{2}-r^{2})^{\nu-\frac12}_{+},\qquad r=|\vx|_{2},
\end{equation}
the family of projections of the uniform measure on a sphere; the marginal spherical distribution of
\cite{odwyer2023geometric} is the member $\nu=\frac{d}{2}-1$. The propagator is not its transform but the
transform of its $(d-2)$th derivative in the length, the \textbf{derivated marginal spherical distribution}
\cite{odwyer2026extendedbodypropagators}:

\begin{proposition}\label{prop:reflection}
Let $d\ge3$. Then, with $\partial^{d-2}_{L}$ taken in the sense of distributions on $L\in(0,\infty)$,
\begin{equation}\label{eq:prop1}
G(m,\vx)=c_{d}\,r^{-(d-2)}\,\Lap|^{m}_{L}\Big[\partial^{d-2}_{L}\rho^{\frac{d}{2}-1}_{L}(\vx)\Big],
\qquad c_{d}=\frac{(2\pi)^{-\frac{d}{2}}\sqrt{\pi}}{\Gamma(\frac{d-1}{2})2^{\frac{d}{2}-1}}.
\end{equation}
\end{proposition}

\begin{remark}\label{rem:branch}
At $d=3$ Equation~\eqref{eq:prop1} reads
\[
G(m,\vx)=\frac{1}{4\pi r}\Lap|^{m}_{L}\big[\delta(L-r)\big]=\frac{e^{-mr}}{4\pi r}:
\]
the length law of the propagator is carried entirely by straight paths of the minimal length $r$. In
Theorem C the product of first order operators supplies the $d-2$ derivatives.
\end{remark}

\subsection{From Paths to Surfaces}\label{sec:dictionary}
The measure quoted in Theorem C counts directed paths between two points, and is transformed
from the length of those paths to the mass as its conjugate variable. Everything this paper
does is the same construction one dimension up: a measure counting surfaces between two
contours, transformed from the area of those surfaces to the brane tension as its conjugate
variable. The dictionary is the following one.

\begin{center}
\small
\begin{tabular}{>{\raggedright\arraybackslash}p{0.44\textwidth}>{\raggedright\arraybackslash}p{0.48\textwidth}}
\hline
one dimensional & two dimensional\\
\hline
directed path between two points & worldsheet $K\in\Gamma_{\sigma_{i},\sigma_{j}}$ between two contours\\
length $L$ & area $A$\\
mass $m$ & brane tension $T$\\
$\Lap|^{m}_{L}$ & $\Four|^{T}_{A}$\\
displacement $r=|\vx|_{2}$ & minimal area $\mu_{\min}$; $=\sqrt{b/2}$ when flat\\
straight segment (shortest path) & Plateau solution $K^{*}$ (least area surface)\\
derivated marginal spherical $\partial^{d-2}_{L}\rho^{\frac{d}{2}-1}_{L}$ & Fisk density $f_{\alpha}$ of Equation~\eqref{eq:fisk}\\
$G(m,\vx)$ & $K_{l^{*}_{2}}(\sigma_{i},\sigma_{j})$\\
\hline
closed geodesic of length $\ell(\gamma)$ in a compact direction & wrapped minimal surface of area $\mu_{a}$ in a class $a$\\
sum over images $\sum_{\gamma}w_{\gamma}e^{-m\ell(\gamma)}$ & sum over classes $\sum_{a}w_{a}e^{-T\mu_{a}}$\\
Feynman diagram: paths meeting at vertices & complex with seams: surfaces meeting along curves\\
fermion: expectation of the last direction, contracted with $\gamma^{\mu}$ (Proposition~\ref{prop:dirac}) & not treated here\\
\hline
\label{tab:diction}
\end{tabular}
\end{center}

The rows below the second rule are those which this paper adds to the dictionary of
\cite{odwyer2026extendedbodypropagators}. The first two are the subject of
Sections~\ref{sec:heuristic} and~\ref{sec:examples}: when the ambient space has compactified
directions, the shortest path between two points is replaced by a family of closed geodesics, one in
each free homotopy class, and the minimal surface between two contours is replaced by a family of
minimal surfaces, one in each wrapping class; the one dimensional measure then returns a sum over
images weighted by $e^{-m\ell(\gamma)}$ (Section~\ref{sec:ex:selberg} is an exact instance, through the hyperboloid model of
\cite{odwyer2023geometric}), and the
two-dimensional measure returns, under the class concentration hypothesis of
Definition~\ref{def:classconc}, a sum over wrapping classes weighted by $e^{-T\mu_{a}}$, each term being
the transform of a Fisk law of scale $\mu_{a}$ (Theorem~\ref{thm:mixture}).

The last two rows record how the one dimensional measure has already been extended beyond free
scalars, and how the author expects that extension to read one dimension up. In
\cite{odwyer2023geometric} the author showed that the point correlators of scalar perturbative QFT are
Fourier transforms of the volume of the space of paths which realise a given Feynman diagram: the edges of
the diagram are paths drawn from the one dimensional measure, its vertices are the points at which those
paths meet, and each vertex carries the coupling constant of the interaction. The interacting extended body
amplitude is expected to follow by the same prescription with no new ingredient: it is the transform of the
volume of the space of mixed dimensional simplicial complexes realising a given worldsheet topology, the
surfaces meeting along seams in the role played by the vertices of a Feynman diagram, and the topology
weighted by the string coupling in the role played by the vertex coupling. This is the sense in which the
measure of \cite{odwyer2026extendedbodypropagators} is defined over possibly mixed dimensional complexes.
The fermionic propagator requires no new measure either: it is the expectation, under the measure already
defined, of a vector built from the direction of the last step of the path, contracted with the Clifford
generators. This is stated exactly in Proposition~\ref{prop:dirac} below. The corresponding statement for
extended bodies, whose fermions are expected to live on the boundaries of surfaces, is not treated in this
paper.

It is worth setting the measure down explicitly here, since the results of
Sections~\ref{sec:triangle} and~\ref{sec:reduction} are computed with it. Let $\sigma_{i}$ and $\sigma_{j}$ be two disjoint
boundary contours and let $\Gamma_{\sigma_{i},\sigma_{j}}$ be the set of polyhedral surfaces
interpolating them. A given $K\in\Gamma_{\sigma_{i},\sigma_{j}}$ carries a skeleton of $M$ one
dimensional arms, or spines, joining $\sigma_{i}$ to $\sigma_{j}$; the measure assigned to
$K$ is the product over those $M$ spines of the marginal spherical measure
$\rho^{\frac{d}{2}-1}_{L}$ of Equation~\eqref{eq:rho}, and the $d-2$ derivatives of
Proposition~\ref{prop:reflection} are applied \emph{after} the pushforward, in the length
variable, exactly as the product $\prod_{j}(m(p-1+\frac{1}{dp})+\va_{j}*\nabla)$ stands outside the
continuum multinomial in Theorem C. The faces of $K$ are the two simplices spanned by
consecutive spines and $\mu(K)$ is the sum of their areas, so that $\mu$ is the Nambu--Goto area
of the complex. The extended body propagator $K_{l^{*}_{2}}(\sigma_{i},\sigma_{j})$ is then the
Fourier transform, from $\mu(K)$ to the brane tension $T$, of the pushforward of that product
measure under $K\mapsto\mu(K)$, followed by the derivatives just described. Since the description just
given has been left in words in \cite{odwyer2026extendedbodypropagators}, it is set down once
explicitly in Definition~\ref{def:measure}, at finite resolution, where it is well defined without
further argument.

\begin{definition}[The extended body measure at finite resolution]\label{def:measure}
Fix $d\ge2$, an isotropic direction system $A_{p}=\{\va_{j}\}_{j=1}^{p}$ in the sense of
Definition~\ref{def:dirsys}, a length $\tau>0$, two closed contours
$\sigma_{i},\sigma_{j}:[0,2\pi)\to\R^{d}$, and an integer $M\ge1$. Put $t_{k}=2\pi k/M$,
$x_{k}=\sigma_{i}(t_{k})$ and $y_{k}=\sigma_{j}(t_{k})$ for $k=1,\dots,M$, indices being read modulo
$M$.
\begin{enumerate}
\item \emph{Spines.} A spine from $x$ to $y$ of length $\tau$ is a path of the continuum multinomial measure of
Equation~\eqref{eq:cm} in the directions $\va_{1},\dots,\va_{p}$ which spends length $v_{j}$ in the direction
$\va_{j}$, where $\sum_{j}v_{j}=\tau$ and $\sum_{j}v_{j}\va_{j}=y-x$. The spines from $x$ to $y$ of length $\tau$
carry the measure
\begin{equation}\label{eq:spinemeasure}
\begin{pmatrix}\sum_{i}v_{i}\\ v_{1},\dots,v_{p}\end{pmatrix}
\delta\Big(\tau-\sum_{j=1}^{p}v_{j}\Big)\,\delta\Big(y-x-\sum_{j=1}^{p}v_{j}\va_{j}\Big)\,d\vv
\end{equation}
on $\vv\in\R^{p}_{+}$. Given $\vv$, a spine is a path of the path polytopes $P(\vv,c)$ of
Equation~\eqref{eq:polytope}, $c\in D(n,p)$, written in the coordinates $\vv$ and chosen uniformly, completed to
$y$ by the length it has not yet spent in each direction $\va_{j}$, taken in the order $j=1,\dots,p$, and
parametrised by its length. This is the integrand of Theorem C at fixed length $\tau$, before the product of first
order operators in Equation~\eqref{eq:thmC} is applied. We write the thin coefficient, which counts the paths
spending exactly $v_{j}$ in each direction and so ending at $y$ without completion, with square brackets; in the
sense of distributions on $\R^{p}$, the coefficients being extended by zero,
\[
\begin{bmatrix}\sum_{i}v_{i}\\ v_{1},\dots,v_{p}\end{bmatrix}
=\partial_{v_{1}}\cdots\partial_{v_{p}}\begin{pmatrix}\sum_{i}v_{i}\\ v_{1},\dots,v_{p}\end{pmatrix},
\]
and after the weighting $e^{-ms_{p}\sum_{j}v_{j}}$ of Theorem C, with $s_{p}=p-1+\frac{1}{dp}$, this mixed
derivative becomes the product of first order operators in Equation~\eqref{eq:thmC}. The total mass of
Equation~\eqref{eq:spinemeasure},
\[
W^{p}_{\tau}(y-x)=\int_{\R^{p}_{+}}\begin{pmatrix}\sum_{i}v_{i}\\ v_{1},\dots,v_{p}\end{pmatrix}
\delta\Big(\tau-\sum_{j}v_{j}\Big)\,\delta\Big(y-x-\sum_{j}v_{j}\va_{j}\Big)\,d\vv,
\]
depends only on $y-x$ and $\tau$; it is the length--displacement density of the one dimensional measure of
Theorem C and \cite{odwyer2023geometric}, which after the normalisation of Theorem C is carried, as $p\to\infty$,
by the marginal spherical family $\rho^{\frac{d}{2}-1}_{\tau}(y-x)$ of Equation~\eqref{eq:rho}. We write
$Q^{p}_{\tau}(x\to y)$ for the law of the spines from $x$ to $y$ of length $\tau$, normalised to one.
\item \emph{Surface.} Given spines $\gamma_{1},\dots,\gamma_{M}$ with $\gamma_{k}$ running from $x_{k}$ to
$y_{k}$, 
write $x_{k}=z_{k,0},z_{k,1},\dots,z_{k,n_{k}}=y_{k}$ for the endpoints of the segments of $\gamma_{k}$ in order along
it, the segments of its word followed by its $p$ completion segments, so that
$\gamma_{k}$ is the polygon with the $n_{k}$ segments $[z_{k,i-1},z_{k,i}]$. Put $n=\max_{k}n_{k}$, and bring every
spine to $n$ segments by repeating $n-n_{k}$ of these points, the positions of the repeats chosen uniformly among
the $\binom{n}{n_{k}}$ possibilities, independently for each $k$, and the indices $i$ relabelled $0,\dots,n$. A
repeated point is a segment of length zero and leaves the spine unchanged as a set. For $1\le k\le M$ and
$0\le i<n$, the quadrilateral $z_{k,i},z_{k,i+1},z_{k+1,i+1},z_{k+1,i}$ between the $i$th segments of consecutive
spines is cut along one of its two diagonals, chosen with probability $\frac12$ independently for each $(k,i)$,
into the two triangles
\[
\begin{gathered}
[z_{k,i},z_{k,i+1},z_{k+1,i}],\ [z_{k,i+1},z_{k+1,i+1},z_{k+1,i}]\qquad\text{or}\\
[z_{k,i},z_{k,i+1},z_{k+1,i+1}],\ [z_{k,i},z_{k+1,i+1},z_{k+1,i}].
\end{gathered}
\]
Write $\omega$ for the law of these choices of repeats and diagonals, and let $K=K(\gamma_{1},\dots,\gamma_{M})$ be the
polyhedral complex of the $2Mn$ triangles. Its faces are the two simplices spanned by consecutive spines at each
level $i$, every segment of every spine is one of its edges, and its boundary is the pair of polygons with
vertices $x_{1},\dots,x_{M}$ and $y_{1},\dots,y_{M}$, inscribed in $\sigma_{i}$ and $\sigma_{j}$ at the nodes
$t_{k}$.
Its area is $\mu(K)=\sum\Vol_{2}$ over these triangles, $\Vol_{2}(v_{1},v_{2})=\frac12\|v_{1}\wedge v_{2}\|$ being the area of the triangle spanned by
two of its edges $v_{1},v_{2}$, so that $\mu(K)$ is the Nambu--Goto area of the complex.
\item \emph{Area law.} The area law is the pushforward
\[
\,\nu^{p,M}_{\sigma_{i},\sigma_{j}}=\big(\mu\circ K\big)_{\#}
\Big(\bigotimes_{k=1}^{M}Q^{p}_{\tau}(x_{k}\to y_{k})\otimes\omega\Big),
\]
a probability measure on $[0,\infty)$. The product of the total masses
$\prod_{k}W^{p}_{\tau}(y_{k}-x_{k})$ depends only on the boundary data; it is the
product over the spines of the marginal spherical factors described in Section~\ref{sec:dictionary}, and it
multiplies the propagator.
\item \emph{Propagator.} The extended body propagator at finite resolution is its transform against the
tension, $\int e^{iTA}\,\,\nu^{p,M}_{\sigma_{i},\sigma_{j}}(dA)$, or
$\int e^{-TA}\,\,\nu^{p,M}_{\sigma_{i},\sigma_{j}}(dA)$ in the imaginary time setting of
Section~\ref{sec:concentration}, with the $d-2$ derivatives of Proposition~\ref{prop:reflection}
applied after the pushforward as described above.
\end{enumerate}
The measure of this paper is the limit of these objects as $p\to\infty$,  and then
$M\to\infty$, the total masses being normalised as in Theorem C.
\end{definition}

Every ingredient of Definition~\ref{def:measure} is finite, so at finite resolution the area law is a
finite positive measure on $[0,\infty)$. What is not established (in this definition) is either of the two limits. The spine
procedure is available in Euclidean and in Lorentzian signature \cite{odwyer2023geometric,odwyer2023relativistic},
so Definition~\ref{def:measure}, and its extension to $ p$-dimensional complexes below, may be set in either.

The same prescription is conjectured to extend beyond surfaces. Let $p\ge1$ and let two $p-1$ dimensional boundary data
be given. The conjecture is that the measure over $p$ dimensional simplicial complexes
interpolating them is obtained by exactly the prescription above and by no other ingredient: the
skeleton of the complex carries one dimensional spines, each drawn from the marginal spherical
measure; the $p$ volume of a $p$ simplex of the complex is the Gram determinant
$\Vol_{p}(v_{1},\dots,v_{p})=\frac{1}{p!}\sqrt{\det(v_{i}\cdot v_{j})}=\frac{1}{p!}\|v_{1}\wedge\cdots\wedge v_{p}\|$
of the $p$ spines $v_{1},\dots,v_{p}$ which span it, so that the sum of those volumes is the Nambu--Goto volume of the complex,
which is the simplicial extension of the Nambu--Goto action; and the $p$ brane propagator is the
transform of the pushforward of the spine measure under that volume, against the brane tension as
conjugate variable. At $p=1$ the Gram determinant is the length of a segment and the prescription
returns the construction of \cite{odwyer2023geometric}; at $p=2$ it is the area of a triangle and the
prescription returns the measure of this paper and \cite{odwyer2026extendedbodypropagators}. What is being conjectured is only that no new
ingredient is required at higher $p$, namely the same spines, the same product measure over the
skeleton, and the Gram determinant as the volume element. The law of that volume for $p\ge3$,
which the author intends to treat separately, is conjectured to be the law of the Gram
determinant of a simplex spanned by $p$ many marginal spherical arms (constrained by the boundary
data).

At $p=2$, what is not established about Definition~\ref{def:measure} lies entirely in its limit in the spine count $M$, though
the author expects the limit $M\to\infty$ to follow from making rigorous the one step taken in \cite{odwyer2026extendedbodypropagators}, Assumption~\ref{ass:transport} below. Rather than construct the limiting measure and then compute its area law, the author's prototype of a proof in \cite{odwyer2026extendedbodypropagators} shows that the area
law at finite but large $M$ is approximately the Fisk law of Equation~\eqref{eq:fisk}, with an
error controlled in $M$; the existence of the limit then follows from the convergence of those
approximations rather than being assumed in advance. The numerical evidence of
\cite{odwyer2026extendedbodypropagators} is organised around exactly this statement; \cite{odwyer2026extendedbodypropagators} also contains most of the proof of this statement except for an intuitive, yet computationally difficult, result about whether a simplicial complex maps to an approximate simplicial complex under a continuum ambient isotopy. For completeness in our dictionary, we now state a theorem for the fermionic propagator. This is the genuine extension of the Feynman checkerboard picture \cite{feynman_hibbs_styer_2017}.

\begin{proposition}[The Dirac propagator]\label{prop:dirac}
Let $G(m,\vx)$, $\{A_{p}\}_{p}$ and $\{\va_{j}\}_{j=1}^{p}$ be as in Theorem C and $s_{p}=p-1+\frac{1}{dp}$. For
$1\le j\le p$ write $\begin{bmatrix}\cdot\end{bmatrix}_{j}$ for the thin coefficient restricted to the paths whose last
step is in the direction $\va_{j}$. Let $\gamma^{1},\dots,\gamma^{d}$ satisfy
$\gamma^{\mu}\gamma^{\nu}+\gamma^{\nu}\gamma^{\mu}=2\delta^{\mu\nu}$, write $\gamma*\va=\gamma_{\mu}a^{\mu}$, and let
$S(m,\vx)$ be the kernel of $(\gamma*\nabla+m)^{-1}$ on $\R^{d}$. Then, in the sense of tempered distributions,
\begin{equation}\label{eq:dirac}
\begin{split}
S(m,\vx)=\lim_{p\to\infty}\frac{m^{p}}{dm^{2}p^{2}}\int_{\R^{p}_{+}}e^{-ms_{p}\sum_{j}v_{j}}
\Bigg(&m\begin{bmatrix}m\sum_{i}v_{i}\\ mv_{1},\dots,mv_{p}\end{bmatrix}\\
&+dmp\sum_{j=1}^{p}(\gamma*\va_{j})\begin{bmatrix}m\sum_{i}v_{i}\\ mv_{1},\dots,mv_{p}\end{bmatrix}_{j}\Bigg)\\
&\times\delta\Big(\vx-\sum_{j=1}^{p}v_{j}\va_{j}\Big)\,d\vv .
\end{split}
\end{equation}
The first term alone gives $mG(m,\vx)$, which is Theorem C, and the second alone gives $-\gamma*\nabla G(m,\vx)$.
\end{proposition}
\begin{proof}
Write $z_{j}=ms_{p}+i\va_{j}*\vk$ and take $\Four|^{\vk}_{\vx}$. Each step of a path in the direction $\va_{j}$
contributes $\int_{0}^{\infty}me^{-z_{j}\lambda}d\lambda=m/z_{j}$, so a path whose Smirnov word is $c\in D(n,p)$
contributes $\prod_{k=1}^{n}m/z_{c_{k}}$ to the transform of
$m^{p}\int e^{-ms_{p}\sum_{j}v_{j}}\begin{bmatrix}\cdot\end{bmatrix}\delta(\vx-\sum_{j}v_{j}\va_{j})\,d\vv$. In the
integral of Theorem C the same path also carries, in each direction $\va_{j}$, the length it has not yet spent,
which contributes a further $z_{j}^{-1}$; the product of operators in Equation~\eqref{eq:thmC} multiplies the
transform by $\prod_{j}z_{j}$ and removes these factors, so that the first term is Theorem C at every finite $p$.
Let $u_{j}$ be the sum of $\prod_{k}m/z_{c_{k}}$ over the words ending in $j$. Since adjacent letters differ,
$u_{j}=\frac{m}{z_{j}}\big(1+\sum_{i\ne j}u_{i}\big)$, so that
\[
1+\sum_{j}u_{j}=\Big(1-\sum_{j}\frac{m}{z_{j}+m}\Big)^{-1},\qquad
\sum_{j}\va_{j}u_{j}=\Big(1-\sum_{j}\frac{m}{z_{j}+m}\Big)^{-1}\sum_{j}\frac{m\va_{j}}{z_{j}+m},
\]
the series converging absolutely since at $\vk=0$ one has $\sum_{j}m/(z_{j}+m)=dp^{2}/(dp^{2}+1)<1$. Here
$z_{j}+m=m(p+\frac{1}{dp})+i\va_{j}*\vk$. Since $A_{p}$ is closed under $\va\mapsto-\va$, Equation~\eqref{eq:isotropy}
gives, pointwise in $\vk$ and with corrections of relative order $|\vk|^{2}/(m^{2}p^{2})$,
\[
dp^{2}\Big(1-\sum_{j}\frac{m}{z_{j}+m}\Big)\to1+\frac{|\vk|^{2}}{m^{2}},\qquad
dp\sum_{j}\frac{m\va_{j}}{z_{j}+m}\to-\frac{i\vk}{m}.
\]
Hence $\frac{1}{dm^{2}p^{2}}\big(1+\sum_{j}u_{j}\big)\to(|\vk|^{2}+m^{2})^{-1}$, the transform of $G$, and
$\frac{1}{mp}\sum_{j}\va_{j}u_{j}\to-i\vk(|\vk|^{2}+m^{2})^{-1}$, the transform of $-\nabla G$. Since the real part of
$1-\sum_{j}m/(z_{j}+m)$ is at least $(dp^{2}+1)^{-1}$, both are bounded by a polynomial in $|\vk|$ uniformly in $p$,
so the convergence holds in the sense of tempered distributions. Finally $S=(m-\gamma*\nabla)G$.
\end{proof}

The scalar propagator is thus the scalar part of the expectation of $m+dmp\,\gamma_{\mu}a^{\mu}_{\mathrm{last}}$
under the measure, and the fermionic part is the expectation of the vector $dmp\,\va_{\mathrm{last}}$
contracted with the Clifford generators. The factor $dmp$ compensates the bias of the last step towards $\vx$,
which is of order $(mp)^{-1}$.

The above proof is near identical to the algebraic proof of its scalar analogue given in \cite{odwyer2026extendedbodypropagators}. Furthermore, the right-hand column of Table~\ref{tab:diction} (more specifically, its rows that are above the dividing line) is established in \cite{odwyer2026extendedbodypropagators}; the results of that paper
which are used below are collected in Section~\ref{sec:prior}.

\section{Results Used from the Single-Surface Theory}\label{sec:prior}

The following results of \cite{odwyer2026extendedbodypropagators} are used below. They are stated without
proof or derivation.

\subsection{The Fisk law and the loop space propagator}\label{sec:fisklaw}

\begin{definition}\label{def:fisk}
For $\alpha>0$ the Fisk density of scale $\alpha$ is
\[
f_{\alpha}(A)=\frac{2\alpha^{2}A}{(\alpha^{2}+A^{2})^{2}}\mathbf{1}_{A>0},\qquad
\int_{0}^{\infty}f_{\alpha}=1,\qquad \mathbb{P}(A>a)=\frac{1}{1+(a/\alpha)^{2}}.
\]
We write $f^{\mathrm{odd}}_{\alpha}$ for its odd extension to $\R$. This is
Equation~\eqref{eq:fisk} with the normalisation supplied.
\end{definition}

The loop space propagator of a string derived by Ansoldi, Aurilia, and Spallucci \cite{Ansoldi_1996} is
\begin{equation}\label{eq:ansoldi}
G(m^{2})=\int_{0}^{\infty}dW\,e^{-\frac{im^{2}W}{2}}\Big(\frac{m^{2}}{2i\pi W}\Big)^{\frac32}
e^{\frac{im^{2}b}{4W}},
\end{equation}
where $b$ is the areal invariant of the two boundary loops defined in Equation~\eqref{eq:stokes} below, and the
mass is related to the tension by $m^{2}=sT$ for a constant $s$. For $b>0$ it is the sine transform of the
Fisk law of scale $\sqrt{b/2}$:
\begin{equation}\label{eq:thm1}
G(m^{2})=\frac{-i}{\pi\sqrt{2b}}m^{2}e^{-m^{2}\sqrt{b/2}}
=\frac{-2i}{\pi^{2}b}\int_{0}^{\infty}f_{\sqrt{b/2}}(A)\sin\big(m^{2}A\big)dA .
\end{equation}
With the exponent $\frac32$ of Equation~\eqref{eq:ansoldi} replaced by $\frac{D-1}{2}$, $D\ge3$, the same
statement holds, up to a constant, with $f_{\sqrt{b/2}}$ replaced by $A(\alpha^{2}+A^{2})^{-D/2}$ at
$\alpha=\sqrt{b/2}$. The Fisk law of scale $2\pi$ is also the area law of the disk partition function of JT
gravity \cite{Stanford_2022}, and its degenerate tail $A^{-3}$ is that of the two point tachyon amplitude at
$D=4$ \cite{Erbin_2019}.

\subsection{The area law of a triangle}\label{sec:triangle}

The area of a triangle whose side is fixed by the boundary datum, and whose arm has transverse excursion with
density proportional to $(1+\beta|\vec{w}|^{2})^{-d/2}$, $\beta>0$, in the two plane orthogonal to that side,
has density proportional to $A(\alpha^{2}+A^{2})^{-d/2}$; at $d=4$ this is the Fisk law. When the excursions
of neighbouring arms decorrelate, the tail index of the area law is halved, from $d-2$ to $\frac{d-2}{2}$.

\subsection{Concentration on the minimal surface}\label{sec:reduction}\label{sec:concentration}

For two oriented boundary contours $\sigma_{i},\sigma_{j}$ and any oriented $K\in\Gamma_{\sigma_{i},\sigma_{j}}$,
\begin{equation}\label{eq:stokes}
b^{\mu\nu}_{\sigma_{i},\sigma_{j}}=\int_{\sigma_{j}}x^{\mu}dx^{\nu}-\int_{\sigma_{i}}x^{\mu}dx^{\nu}
=\int_{K}dx^{\mu}\wedge dx^{\nu},
\qquad b=b^{\mu\nu}_{\sigma_{i},\sigma_{j}}b_{\sigma_{i},\sigma_{j},\mu\nu},
\end{equation}
so that $b$ is the squared norm of the signed shadow of $K$, in which a piece of $K$ whose normal has reversed
cancels against the sheet it folds over. Write
$\mu_{\min}=\inf\{\mu(K)\mid K\in\Gamma_{\sigma_{i},\sigma_{j}}\}$ for the area of the Plateau solution.

\begin{proposition}[The signed area bound]\label{prop:signedbound}
For every oriented $K\in\Gamma_{\sigma_{i},\sigma_{j}}$, $\sqrt{b/2}\le\mu(K)$, with equality if and only if
$K$ is flat and consistently oriented. In particular $\sqrt{b/2}\le\mu_{\min}$.
\end{proposition}

In imaginary time the propagator is the Laplace transform of the measure of surfaces of area $A$, and at high
tension it concentrates on surfaces close to the Plateau solution \cite{10.4310/jdg/1395321846}:
\begin{equation}\label{eq:conc}
\begin{split}
K_{l^{*}_{2}}(\sigma_{i},\sigma_{j})&=\Lap|^{T}_{A}\big(\{K\mid\mu(K)=A,\ K\in\Gamma_{\sigma_{i},\sigma_{j}}\}\big)\\
&\sim\Lap|^{T}_{A}\big(\{K\mid\mu(K)\in[\mu_{\min},\mu_{\min}+\epsilon_{1}]\}\big)+\mathcal{O}(e^{-T\epsilon_{1}}).
\end{split}
\end{equation}
From this, \cite{odwyer2026extendedbodypropagators} obtains the form of the two contour propagator used
throughout this paper. We state it as a proposition conditional on the one step which
\cite{odwyer2026extendedbodypropagators} argues but does not prove.

\begin{assumption}[Transport]\label{ass:transport}
Let two pairs of boundary contours bound unique minimal surfaces of equal area. The area preserving map between
the two minimal surfaces extends to an ambient isotopy between neighbourhoods of them, which carries polyhedral
surfaces near the one to polyhedral surfaces near the other with the same area to leading order at high tension.
\end{assumption}

\begin{proposition}[The two contour propagator]\label{hyp:fisk}
Assume Assumption~\ref{ass:transport}. Let $\sigma_{i}$ and $\sigma_{j}$ bound a unique minimal surface, of area $\mu_{\min}$. At high tension the area law
of the measure of Definition~\ref{def:measure} between them is the Fisk law of scale $\mu_{\min}$, so that the
extended body propagator is, up to normalisation, the transform of $f_{\mu_{\min}}$.
\end{proposition}

Proposition~\ref{hyp:fisk} is proved in
\cite{odwyer2026extendedbodypropagators} under Assumption~\ref{ass:transport}, which is the step argued there but
not proved: that a simplicial complex near one minimal surface is carried to an approximate simplicial complex
near the other.

\begin{remark}\label{rem:quench}
On the Fisk branch the scale $\mu_{\min}$ is the median of a law supported down to the origin; on the
compactly supported branch $A(\alpha^{2}-A^{2})^{-2}\mathbf{1}_{0<A<\alpha}$, obtained by the substitution
$\alpha^{2}\mapsto-\alpha^{2}$, the same scale is the endpoint of the support.
\end{remark}

\section{The Heuristic: Minimal Surfaces and Their Deformations}\label{sec:heuristic}

The heuristic of this paper refines Equation~\eqref{eq:polyakov} by organising its sum around the minimal
surfaces of the ambient geometry. On a target with compactified directions the manifolds of $\Omega$ (defined with Equation~\eqref{eq:polyakov}) fall
into wrapping classes, each class contains one or more minimal surfaces, and every manifold of the class is
a deformation of one of them. Regrouping Equation~\eqref{eq:polyakov} accordingly, the author proposes
\begin{equation}\label{eq:heuristic}
\sum_{M\in\Omega}e^{iT\mu(M)}
=\sum_{a\in\mathcal{C}}\ \sum_{K^{*}\in\mathrm{Min}_{a}}\ \sum_{\substack{M\text{ a deformation}\\\text{of }K^{*}}}e^{iT\mu(M)}
\;\approx\;\sum_{a\in\mathcal{C}}\frac{w_{a}}{i\pi\mu_{a}T}\int_{\R}e^{iTA}f^{\mathrm{odd}}_{\mu_{a}}(A)\,dA .
\end{equation}
Here $\mathcal{C}$ is the set of wrapping classes, $\mathrm{Min}_{a}$ the set of minimal surfaces in the
class $a$, $\mu_{a}$ their area, and $w_{a}$ the number of them, counted with orientation and
automorphisms; $f^{\mathrm{odd}}_{\mu_{a}}$ is the Fisk law of Definition~\ref{def:fisk} at scale $\mu_{a}$,
and the factor $(i\pi\mu_{a}T)^{-1}$ is the normalisation of a single sheet fixed by
Equation~\eqref{eq:thm1} (Proposition~\ref{prop:sheet} below).
The first equality is a regrouping. The second carries the content of the heuristic, and has two parts:
the weight of a class is the number of minimal surfaces which the geometry admits in it, and the sum over
the deformations of each minimal surface is carried by the Fisk law at its area, as
Proposition~\ref{hyp:fisk} states for a single minimal surface. Section~\ref{sec:examples} shows that its right hand side, written as $\sum_{a}w_{a}e^{-T\mu_{a}}$ by
Proposition~\ref{prop:sheet}, is exact for every theory listed there,
with the weights read off from the theory. This section makes the right hand side precise: how the sine
transform arises from it (Section~\ref{sec:signed}), what a single term of it is
(Section~\ref{sec:single}), and how the sum over classes is formed (Section~\ref{sec:compact}).

Throughout this section and the next, for $\mu>0$ and $T>0$ we write
\begin{equation}\label{eq:sheet}
\mathfrak{E}_{\mu}(T)=\frac{2}{\pi\mu T}\int_{0}^{\infty}f_{\mu}(A)\sin(TA)\,dA ,
\end{equation}
and call $\mathfrak{E}_{\mu}$ the single sheet of scale $\mu$.

\subsection{Signed areas and the sine transform}\label{sec:signed}

Without any rule for orientation, Equation~\eqref{eq:polyakov} is the characteristic function of the unsigned
area; for the Fisk law it is
\[
Z(T)=\int_{0}^{\infty}e^{iTA}f_{\alpha}(A)\,dA=\int_{0}^{\infty}f_{\alpha}(A)\cos(TA)\,dA+i\int_{0}^{\infty}f_{\alpha}(A)\sin(TA)\,dA .
\]
The two parts behave differently at large $T$. The sine part is $\frac{\pi\alpha}{2}Te^{-\alpha T}$: it decays
exponentially at the rate set by the minimal area, and it is this part which Equation~\eqref{eq:thm1} identifies
with the loop space propagator. The cosine part decays only as a power, $-2\alpha^{-2}T^{-2}$, because $f_{\alpha}$
vanishes linearly at $A=0$; it carries no exponential dependence on $\alpha$ and at large $T$ it dominates. To
recover the propagator from Equation~\eqref{eq:polyakov} one must therefore keep the sine part and discard the
cosine part. Nothing is lost in doing so. Since the area is nonnegative, $Z$ extends analytically to
$\operatorname{Im}T>0$, so its real part is the Hilbert transform of its imaginary part,
$\operatorname{Re}Z(T)=\frac{1}{\pi}\,\mathrm{P}\!\int_{\R}\frac{\operatorname{Im}Z(T')}{T'-T}\,dT'$, and the cosine part
is determined by the sine part. The sine part is the part of $Z$ which is odd under $T\mapsto-T$, and since
$e^{iT(-A)}=e^{i(-T)A}$, reversing the sign of an area has the same effect as reversing $T$. Counting a surface and
its reversal with opposite signs, as in Definition~\ref{def:odd} below, is therefore the geometric form of keeping
the odd part. It is a choice, made so as to agree with Equation~\eqref{eq:thm1}, and not a consequence of
Definition~\ref{def:measure}.

The manifolds of $\Omega$ in Equation~\eqref{eq:polyakov} are oriented: the boundary data
$C_{1}\sqcup C_{2}$ are, and the areal invariant of Equation~\eqref{eq:stokes} uses that orientation.
Reversing the orientation of $M\in\Omega$ produces a manifold $\bar{M}$ of the same area whose tangent
$2$-vector is reversed at every point. Write $A_{s}(M)=\mu(M)$ and $\epsilon(M)=1$ if $M$ is oriented
compatibly with the boundary data, and $A_{s}(\bar{M})=-\mu(M)$ and $\epsilon(\bar{M})=-1$ for its
reversal. The measure of Definition~\ref{def:measure} does not see orientation: $\mu(K)$ is an unsigned
area, and nothing in the construction requires a sign. The following is therefore a choice added to the
model, which orients the manifolds and fixes the behaviour of the measure at negative areas. It is not
forced, and the alternative is recorded after Proposition~\ref{prop:sine}.

\begin{definition}[Orientation hypothesis]\label{def:odd}
Equation~\eqref{eq:polyakov} is read over oriented manifolds, each weighted by its orientation sign
$\epsilon(M)$, against a measure which is invariant under reversal $M\mapsto\bar{M}$:
\begin{equation}\label{eq:polyakovP}
\sum_{M\in\Omega}\epsilon(M)\,e^{iTA_{s}(M)}=\int_{\R}e^{iTA}\,\mathcal{P}(dA),
\end{equation}
where $\mathcal{P}$ is the pushforward, under the signed area $A_{s}$, of that measure weighted by
$\epsilon$. Then $\mathcal{P}$ is a signed measure and is odd: $\mathcal{P}(-B)=-\mathcal{P}(B)$ for
every Borel set $B\subset\R$. That is, a surface and its reversal enter with opposite signs.
\end{definition}

This is the convention of Equation~\eqref{eq:stokes} and Proposition~\ref{prop:signedbound}, in which a
piece of a surface whose normal has reversed contributes negatively and cancels against the sheet it
folds over. The weight $\epsilon(M)$ may equally be placed in the exponent. Let $n(M)$ be the number of sheets of
$M$ whose orientation is opposite to that induced by the boundary data, so that $n(M)=0$ and $n(\bar{M})=1$; then
$\epsilon(M)=e^{i\pi n(M)}$ and
\[
\epsilon(M)\,e^{iTA_{s}(M)}=\exp\big(iTA_{s}(M)+i\pi n(M)\big),
\]
the exponential of a quantity which is additive over the sheets of $M$. Equation~\eqref{eq:polyakovP} is therefore
still the characteristic function of an additive functional of the manifold, now complex, and we keep the sign
as a weight only for convenience. This is possible because the signs of distinct sheets commute; the frame
factor of Proposition~\ref{prop:dirac} does not, and must remain outside the exponential.

\begin{proposition}[The sine transform]\label{prop:sine}
Assume Definition~\ref{def:odd}, and suppose that the restriction of $\mathcal{P}$ to $(0,\infty)$ has a
density $p\in L^{1}(0,\infty)$. Then for every real $T$
\[
\int_{\R}e^{iTA}\,\mathcal{P}(dA)=2i\int_{0}^{\infty}p(A)\sin(TA)\,dA=\Four|^{T}_{A}\big(p^{\mathrm{odd}}\big).
\]
\end{proposition}
\begin{proof}
By Definition~\ref{def:odd} the restriction of $\mathcal{P}$ to $(-\infty,0)$ has density $-p(-A)$, and
$\mathcal{P}(\{0\})=0$. Hence $\int_{\R}e^{iTA}\mathcal{P}(dA)=\int_{0}^{\infty}p(A)\big(e^{iTA}-e^{-iTA}\big)dA$.
\end{proof}

The Fisk density needs no separate rule at negative areas: the rational function
$2\alpha^{2}A(\alpha^{2}+A^{2})^{-2}$ is already odd in $A$, so $f^{\mathrm{odd}}_{\alpha}$ is that same
function on all of $\R$. Under the opposite convention, in which a surface and its reversal enter with the
same sign, Equation~\eqref{eq:polyakovP} keeps the even part instead, $2\int_{0}^{\infty}f_{\alpha}(A)\cos(TA)\,dA$,
which is twice the cosine part above and decays only as $-4\alpha^{-2}T^{-2}$.

\subsection{A single minimal surface}\label{sec:single}

\begin{proposition}[A single sheet]\label{prop:sheet}
Let $\alpha>0$. Then for every real $T$
\[
\int_{\R}e^{iTA}f^{\mathrm{odd}}_{\alpha}(A)\,dA=i\pi\alpha T e^{-\alpha|T|},
\qquad\text{equivalently}\qquad
\mathfrak{E}_{\alpha}(T)=e^{-\alpha T}\quad(T>0).
\]
In the normalisation of Equation~\eqref{eq:thm1}, with $b=2\alpha^{2}$ and $m^{2}=T$,
$\mathfrak{E}_{\alpha}(T)=\frac{2\pi i\alpha}{T}G(T)$.
\end{proposition}
\begin{proof}
For $T>0$, closing the contour in the upper half plane, the only singularity of
$f^{\mathrm{odd}}_{\alpha}$ is a double pole at $A=i\alpha$, whose residue against $e^{iTA}$ is
$\frac{\alpha T}{2}e^{-\alpha T}$; the case $T<0$ follows from oddness. The second identity is
Equation~\eqref{eq:sheet}, and the last is Equation~\eqref{eq:thm1}.
\end{proof}

With $\alpha=\mu_{\min}$, Proposition~\ref{prop:sheet} says that a single term of
Equation~\eqref{eq:heuristic}, a minimal surface together with its deformations carried by the Fisk law,
returns, after division by the factor $i\pi\mu_{\min}T$ fixed by the normalisation of
Equation~\eqref{eq:thm1}, the Euclidean weight $e^{-T\mu_{\min}}$ of a single sheet of least area. No Wick
rotation is performed by hand: the law performs it, since its only poles sit at $A=\pm i\mu_{\min}$. This is
the precise sense in which the minimal surface enters. In the one dimensional theory the same role is played
by the straight line of minimal length $r$ (Remark~\ref{rem:branch}).

\begin{remark}[Shifted form]\label{rem:shifted}
The Fisk law is a scale family, $f_{\mu}(A)=\mu^{-1}f_{1}(A/\mu)$, and not a function of $A-\mu$: the
minimal area is its median and the position $\pm i\mu$ of its poles, not a shift of its support
(Remark~\ref{rem:quench}). A shifted form is natural instead for the Laplace transform of
Equation~\eqref{eq:conc}, whose surfaces all have area at least $\mu_{\min}$. Since
\[
e^{-T\mu}=\int_{0}^{\infty}e^{-TA}\,\delta(A-\mu)\,dA,\qquad
Te^{-T\mu}=\int_{0}^{\infty}e^{-TA}\,\delta'(A-\mu)\,dA,
\]
every exact result of Section~\ref{sec:examples} is, in the Laplace representation, a law of the excess
$A-\mu_{a}$ concentrated at zero in each class, and the factor $T$ of Equation~\eqref{eq:thm1} is one
derivative of that law, in the manner of the derivated distribution of Section~\ref{sec:reflection}. In one
dimension the measure already has this form: at $d=3$ its length law is $\delta(L-r)$
(Remark~\ref{rem:branch}). If the deformations are instead given the Fisk law in the excess,
$p(A)=f_{\alpha}(A-\mu)\mathbf{1}_{A\ge\mu}$, then
\[
\int_{0}^{\infty}e^{-TA}p(A)\,dA=e^{-T\mu}\big(1-\alpha T\,g(\alpha T)\big),\qquad
g(z)=\int_{0}^{\infty}\frac{e^{-zt}}{1+t^{2}}\,dt,
\]
which behaves as $2e^{-T\mu}/(\alpha T)^{2}$ at large $T$. The exponent is unchanged, and the deformations
contribute a power of $T$, of the form of a fluctuation determinant. The two representations, the Fisk law
with the sine transform and a shifted law with the Laplace transform, therefore give the same exponential
$e^{-T\mu}$, the first through the poles of the law and the second through its support.
\end{remark}

\subsection{Wrapping classes}\label{sec:compact}

Let the ambient space be $X=\R^{d}\times Y$ with $Y$ a compact Riemannian manifold, or a
quotient $X=\tilde{X}/\Gamma$ of a simply connected space by a discrete group of isometries; these are the
compactified directions. Let $\Omega_{X}$ be defined as $\Omega$ in Equation~\eqref{eq:polyakov} with
$\R^{d}$ replaced by $X$, or as the set of closed $p$-manifolds in $X$ when the amplitude in question is a
vacuum amplitude. Then
\begin{equation}\label{eq:classes}
\Omega_{X}=\bigsqcup_{a\in\mathcal{C}}\Omega_{a}
\end{equation}
over wrapping classes $a$: homotopy classes relative to the boundary for surfaces with boundary; the
topological type of the surface together with the class of its map into $Y$ for closed surfaces; and, for a
quotient $\tilde{X}/\Gamma$, the lifts of the boundary data to $\tilde{X}$, which is the method of images.
For hyperbolic quotients the one dimensional measure has been constructed in this way: the quotient is
taken of a foliation of flat space by hyperboloids, on whose leaves a Fuchsian group acts, and the propagator
is the sum of flat propagators over the images \cite{odwyer2023geometric}. Its spectrum is conjectured there to
be discrete, with masses quantised by the spacings of the deck orbits. Curved quotients of this kind are
therefore treated below as image sums over the flat measure, class by class, and the sums over classes are
assumed to converge on them in the same way. In each class put
\begin{equation}\label{eq:mua}
\mu_{a}=\inf\{\mu(M)\mid M\in\Omega_{a}\}.
\end{equation}
In the cases used below the minimal surfaces are explicit: holomorphic curves in a K\"ahler target minimise
area in their homology class, since by Wirtinger's inequality the area of any surface in the class is at
least the integral of the K\"ahler form over it, with equality exactly for holomorphic curves; a planar
region minimises area among surfaces with its boundary by Proposition~\ref{prop:signedbound}; and on a
compact negatively curved surface each nontrivial free homotopy class of closed curves contains exactly one
closed geodesic, which is the shortest curve in the class.

\begin{definition}[Class concentration hypothesis]\label{def:classconc}
For every class $a$, Proposition~\ref{hyp:fisk} holds about each
minimal surface of the class, so that the contribution of $\Omega_{a}$ to Equation~\eqref{eq:polyakov} is
$w_{a}$ times the transform of the Fisk law of scale $\mu_{a}$, for a number $w_{a}$ which does not depend
on $T$.
\end{definition}

Definition~\ref{def:classconc} is the second equality of Equation~\eqref{eq:heuristic}.
For surfaces with boundary in $\R^{d}$, where there is a single class, it is
Proposition~\ref{hyp:fisk}; on a target with compactified directions it is Proposition~\ref{hyp:fisk} applied class
by class. Under it, Equation~\eqref{eq:heuristic} becomes the following
statement, which is the form in which every example of Section~\ref{sec:examples} is written.

\begin{theorem}[Sums over minimal surfaces]\label{thm:mixture}
Let $\{\mu_{a}\}_{a\in\mathcal{C}}\subset(0,\infty)$ and $\{w_{a}\}_{a\in\mathcal{C}}\subset\R$, and let
$T>0$ be such that $\sum_{a}|w_{a}|e^{-\mu_{a}T}<\infty$. Then
\begin{equation}\label{eq:mixture}
\sum_{a\in\mathcal{C}}w_{a}e^{-\mu_{a}T}=\sum_{a\in\mathcal{C}}w_{a}\,\mathfrak{E}_{\mu_{a}}(T)
=\sum_{a\in\mathcal{C}}\frac{2w_{a}}{\pi\mu_{a}T}\int_{0}^{\infty}f_{\mu_{a}}(A)\sin(TA)\,dA .
\end{equation}
If in addition $\sum_{a}|w_{a}|/\mu_{a}<\infty$, then $p=\sum_{a}\frac{w_{a}}{\mu_{a}}f_{\mu_{a}}$ belongs
to $L^{1}(0,\infty)$ and
\begin{equation}\label{eq:mixture2}
\sum_{a\in\mathcal{C}}w_{a}e^{-\mu_{a}T}=\frac{2}{\pi T}\int_{0}^{\infty}p(A)\sin(TA)\,dA .
\end{equation}
\end{theorem}
\begin{proof}
Equation~\eqref{eq:mixture} is Proposition~\ref{prop:sheet} applied term by term. For
Equation~\eqref{eq:mixture2}, each $f_{\mu_{a}}$ is a probability density, so by Tonelli's theorem
$\int_{0}^{\infty}\sum_{a}\frac{|w_{a}|}{\mu_{a}}f_{\mu_{a}}=\sum_{a}\frac{|w_{a}|}{\mu_{a}}<\infty$, and since
$|\sin|\le1$ dominated convergence exchanges the sum with the integral.
\end{proof}

When the classes form a continuum, the sum is replaced by an integral $\int\rho(d\mu)\,\mathfrak{E}_{\mu}(T)$
against a measure on scales. We call the right-hand side of
Equation~\eqref{eq:mixture} the form of a sum over minimal surfaces.

\begin{remark}[What the weights are]\label{rem:weights}
In the calibrated examples of Sections~\ref{sec:ex:conifold}--\ref{sec:ex:elliptic} the weights are counts of
minimal surfaces in the sense of Equation~\eqref{eq:heuristic}: the number of covers of given degree
weighted by automorphisms, the contribution $n^{-3}$ of the $n$-fold covers of a rigid curve, and the
Gopakumar--Vafa invariants, which are signed integer counts of curves. In the lattice gauge theory examples they are
signed counts of gluings of plaquettes (Section~\ref{sec:ex:lattice2}). In the Selberg trace formula (Section~\ref{sec:ex:selberg}), read through the hyperboloid model of
\cite{odwyer2023geometric}, the weight is the
length of the primitive geodesic divided by $2\sinh\frac{\ell}{2}$. The second factor depends on the class. It
does not count further paths, which the one dimensional measure already contains, but is the Jacobian of the
foliation of flat space by hyperboloids through which that model takes its image sum, and Equation~\eqref{eq:heuristic} absorbs it into
the weight. At first order every weight of Section~\ref{sec:examples} has the same three factors: the
number of distinct primitive minimal surfaces in the class, signed and counted by Euler characteristic when
they form a continuous family; the inverse order of the reparametrisations which fix a multiple cover of
one of them; and a factor from the directions transverse to it, where the theory has them.
\end{remark}

\begin{remark}[Positivity and entropy]\label{rem:bernstein}
If every $w_{a}\ge0$, the left hand side of Equation~\eqref{eq:mixture} is completely monotone in $T$; by the
theorem of Bernstein and Widder \cite{widder1941laplace}, conversely, every completely monotone function of
$T$ is $\int e^{-\mu T}\rho(d\mu)$ for a unique positive measure $\rho$ on $[0,\infty)$. Some mixture of single
sheets therefore exists for any amplitude which is completely monotone in the tension; the content of each
example of Section~\ref{sec:examples} is that the scales are the minimal areas of identified surfaces. If the
number of classes of minimal area at most $A$ grows like $e^{sA}$, the sum converges only for $T>s$: the
threshold is set by the entropy of the surfaces summed, the analogue of the Hagedorn temperature
\cite{atick1988hagedorn}. The divergence belongs to the sum over minimal surfaces, and not necessarily to the measure of
Definition~\ref{def:measure}: in the computations of \cite{odwyer2026extendedbodypropagators} its distribution is observed to have arms that
decorrelate at low tension, and it moves away from the minimal surface. That detachment separates the measure from the minimal surface picture, and the author expects it will hold past this threshold (Section~\ref{sec:entropic}).
\end{remark}

\subsection{Higher dimensions and higher branes}\label{sec:higher}

In ambient dimension $D$, Section~\ref{sec:fisklaw} replaces the Fisk density by $f^{(\gamma)}_{\alpha}(A)=2(\gamma-1)\alpha^{2\gamma-2}
A(\alpha^{2}+A^{2})^{-\gamma}$ with $\gamma=D/2$, so that $f^{(2)}_{\alpha}=f_{\alpha}$. Its sine transform is a point propagator
\cite{odwyer2026extendedbodypropagators}:
\[
\int_{0}^{\infty}f^{(\gamma)}_{\alpha}(A)\sin(TA)\,dA=\frac{2\pi^{\gamma}}{\Gamma(\gamma-1)}\,\alpha^{2\gamma-2}\,T\,
G^{(2\gamma-1)}(T,\alpha),
\]
where $G^{(n)}(m,r)=(2\pi)^{-n/2}(m/r)^{\frac{n}{2}-1}K_{\frac{n}{2}-1}(mr)$ is the Klein--Gordon kernel of
Theorem C in dimension $n$. A sheet of scale $\alpha$ is thus the point propagator in dimension $2\gamma-1$ at
mass $T$ and distance $\alpha$; at $D=4$ this is the three dimensional case of Remark~\ref{rem:branch}. This is
the dictionary entry ``displacement $r$, minimal area $\mu_{\min}$'' of Section~\ref{sec:dictionary} as an
identity. For integer $\gamma$, with
$\mathfrak{E}^{(\gamma)}_{\alpha}(T)=\frac{2}{\pi\alpha T}\int_{0}^{\infty}f^{(\gamma)}_{\alpha}(A)\sin(TA)dA$,
\begin{equation}\label{eq:kernels}
\mathfrak{E}^{(2)}_{\alpha}=e^{-\alpha T},\qquad
\mathfrak{E}^{(3)}_{\alpha}=\tfrac12(1+\alpha T)e^{-\alpha T},\qquad
\mathfrak{E}^{(4)}_{\alpha}=\tfrac18\big(3+3\alpha T+\alpha^{2}T^{2}\big)e^{-\alpha T}.
\end{equation}
Every member decays at the rate $\alpha$. For bodies of dimension $p\ge3$ the quenched minisuperspace
$p$-brane propagator of Ansoldi et al.\ \cite{Ansoldi_2001} has the form of Equation~\eqref{eq:ansoldi} with
the exponent $\frac32$ replaced by an exponent $\theta$, and the same computation gives the volume law
$f^{(\gamma)}$ with $\gamma=\theta+\frac12$. This is an inference from the Schwinger form; the conjecture of
Section~\ref{sec:dictionary} concerns the measure and makes no claim about the law of the $p$-volume.
Section~\ref{sec:ex:ansoldi} uses Equation~\eqref{eq:kernels}.

\subsection{Interactions}\label{sec:interactions}

In one dimension the measure already contains interactions \cite{odwyer2023geometric}. The paths which pass
through a point $\vec{z}$ are exactly the concatenations of a path ending at $\vec{z}$ with a path starting
there, so the measure of the paths realising a Feynman diagram is the product over its edges of the one
dimensional measure, integrated with Lebesgue measure over the positions of its vertices, each vertex carrying
its coupling. These are the position space Feynman rules, read off from the measure with no further input. The
stitch is at a point, and the measure on stitch points is Lebesgue measure on the space in which the
displacement of a path is additive.

For surfaces the stitch is along an intermediate contour $\sigma$, and beyond its closure nothing in
Definition~\ref{def:measure} supplies a measure on $\sigma$. One reduction is available. If
$K\in\Gamma_{\sigma_{i},\sigma_{j}}$ is cut along $\sigma$ into $K_{1}\in\Gamma_{\sigma_{i},\sigma}$ and
$K_{2}\in\Gamma_{\sigma,\sigma_{j}}$, Equation~\eqref{eq:stokes} gives
$b^{\mu\nu}_{\sigma_{i},\sigma_{j}}=b^{\mu\nu}_{\sigma_{i},\sigma}+b^{\mu\nu}_{\sigma,\sigma_{j}}$: the shadow
bivector is additive under cutting, as the displacement of a path is under concatenation, while $b$ is not. In
$\R^{3}$ write $\vec{B}=(b^{23},b^{31},b^{12})$ for the vector dual to the shadow bivector, so that $b=2|\vec{B}|^{2}$
and, for flat $K$, $|\vec{B}|=\mu(K)$. Equation~\eqref{eq:thm1}, with $m^{2}=T$, is then the function
\begin{equation}\label{eq:GB}
G(T,\vec{B})=\kappa\,T\,\frac{e^{-T|\vec{B}|}}{|\vec{B}|},\qquad \kappa=\frac{-i}{2\pi},
\end{equation}
of $\vec{B}\in\R^{3}$.

\begin{proposition}[Stitching]\label{prop:stitch}
For $T>0$ and $\vec{B}\ne0$,
\begin{equation}\label{eq:stitch}
\int_{\R^{3}}G(T,\vec{B}_{1})\,G(T,\vec{B}-\vec{B}_{1})\,d^{3}B_{1}=-i|\vec{B}|\,G(T,\vec{B}).
\end{equation}
Write $\mu=|\vec{B}|$, $\mu_{1}=|\vec{B}_{1}|$ and $\mu_{2}=|\vec{B}-\vec{B}_{1}|$ for the shadow areas of the whole and
of the two halves, $\Delta=\mu_{1}+\mu_{2}-\mu$ for the excess area of the halves over the whole,
$A_{1}=\frac12(\mu+\mu_{1}-\mu_{2})$, and $\phi$ for the angle of $\vec{B}_{1}$ about $\vec{B}$. Then
$(A_{1},\Delta,\phi)$ ranges over $[0,\mu]\times[0,\infty)\times[0,2\pi)$, and
\begin{equation}\label{eq:stitchlaw}
G(T,\vec{B}_{1})\,G(T,\vec{B}-\vec{B}_{1})\,d^{3}B_{1}=\frac{\kappa^{2}T^{2}e^{-T\mu}}{\mu}\;dA_{1}\;
e^{-T\Delta}\,d\Delta\;d\phi .
\end{equation}
\end{proposition}
\begin{proof}
Use cylindrical coordinates $(z,\rho,\phi)$ about the axis through $0$ and $\vec{B}$, with $z$ measured along
$\hat{B}=\vec{B}/\mu$ and $\rho\ge0$ the distance from the axis, so that $d^{3}B_{1}=\rho\,d\rho\,dz\,d\phi$ and
\[
\mu_{1}^{2}=z^{2}+\rho^{2},\qquad \mu_{2}^{2}=(\mu-z)^{2}+\rho^{2}.
\]
Differentiating, $\mu_{1}d\mu_{1}=z\,dz+\rho\,d\rho$ and $\mu_{2}d\mu_{2}=-(\mu-z)\,dz+\rho\,d\rho$, so
\[
\mu_{1}\mu_{2}\,d\mu_{1}\wedge d\mu_{2}=\big(z\rho+(\mu-z)\rho\big)\,dz\wedge d\rho=\mu\rho\,dz\wedge d\rho ,
\qquad\text{hence}\qquad d^{3}B_{1}=\frac{\mu_{1}\mu_{2}}{\mu}\,d\mu_{1}\,d\mu_{2}\,d\phi .
\]
The map $(z,\rho)\mapsto(\mu_{1},\mu_{2})$ is a bijection of the half plane $\rho>0$ onto the set on which the
triangle inequality $|\mu_{1}-\mu_{2}|<\mu<\mu_{1}+\mu_{2}$ holds strictly; its inverse is
$z=(\mu^{2}+\mu_{1}^{2}-\mu_{2}^{2})/(2\mu)$, $\rho=(\mu_{1}^{2}-z^{2})^{1/2}$. The axis $\rho=0$ has measure zero. Next,
the change of variables
\[
A_{1}=\tfrac12(\mu+\mu_{1}-\mu_{2}),\qquad \Delta=\mu_{1}+\mu_{2}-\mu
\]
is affine with Jacobian determinant $\frac12\cdot1-\big(-\frac12\big)\cdot1=1$, so $d\mu_{1}\,d\mu_{2}=dA_{1}\,d\Delta$, and the
triangle inequality becomes $0\le A_{1}\le\mu$ and $\Delta\ge0$. Finally, by Equation~\eqref{eq:GB},
\[
G(T,\vec{B}_{1})\,G(T,\vec{B}-\vec{B}_{1})=\frac{\kappa^{2}T^{2}e^{-T(\mu_{1}+\mu_{2})}}{\mu_{1}\mu_{2}}
=\frac{\kappa^{2}T^{2}e^{-T\mu}\,e^{-T\Delta}}{\mu_{1}\mu_{2}},
\]
and multiplying by $d^{3}B_{1}$, the factor $\mu_{1}\mu_{2}$ cancels and Equation~\eqref{eq:stitchlaw} follows. For
Equation~\eqref{eq:stitch}, integrate the three factors over their ranges,
\[
\int_{0}^{\mu}dA_{1}=\mu,\qquad\int_{0}^{\infty}e^{-T\Delta}\,d\Delta=\frac{1}{T},\qquad\int_{0}^{2\pi}d\phi=2\pi ,
\]
so that the left hand side of Equation~\eqref{eq:stitch} is
$\kappa^{2}T^{2}e^{-T\mu}\mu^{-1}\cdot\mu\cdot T^{-1}\cdot2\pi=2\pi\kappa^{2}Te^{-T\mu}$. Since
$G(T,\vec{B})=\kappa Te^{-T\mu}/\mu$, this is $2\pi\kappa\,\mu\,G(T,\vec{B})$, and $2\pi\kappa=-i$. As an independent
check, the Fourier transforms on $\R^{3}$ of $e^{-Tr}/r$ and of $e^{-Tr}$ are $4\pi(|\vec{k}|^{2}+T^{2})^{-1}$ and
$8\pi T(|\vec{k}|^{2}+T^{2})^{-2}$, so the transform of the convolution of $e^{-Tr}/r$ with itself,
$16\pi^{2}(|\vec{k}|^{2}+T^{2})^{-2}$, is that of $2\pi e^{-Tr}/T$, as found.
\end{proof}

Proposition~\ref{prop:stitch} uses only Equation~\eqref{eq:thm1} and the additivity of the shadow; a derivation of the stitching kernel from Definition~\ref{def:measure}, in the manner of \cite{odwyer2026extendedbodypropagators}, is not given here.

\section{Exact Equivalences}\label{sec:examples}

This section lists the theories whose amplitude has been found to equal a sum over identified surfaces in the
form of Theorem~\ref{thm:mixture}, identically in a stated range of the coupling. By
Remark~\ref{rem:bernstein} some mixture of single sheets exists for any amplitude which is completely monotone
in the tension; what is listed here are the cases in which the scales have been identified with the areas of
specific surfaces. For each theory the section records where it arises, with the source material, then inserts
the Fisk measure step by step, and finally gives a first-order account of how the weights arise in the
geometric picture.

Two kinds of surface appear in every example, and the distinction organises the section. A \emph{class} is a
set of surfaces which cannot be deformed into one another. It is fixed by two things: the topology of the
surface, that is its number of components, its genus and its boundaries; and the homotopy class, relative to
the boundary, of its map into the target, which can differ only when the target has compactified directions.
Each class has its own minimal surface and contributes its own sheet, with weight $w_{a}$. Every other surface of
a class is a deformation of its minimal surface. Deformations do not contribute further sheets; they enter the
law of the excess of the one sheet of their class (Section~\ref{sec:entropic}). Both ingredients are needed: the
curves of a given degree in Section~\ref{sec:ex:localp2} differ in genus, though not in area: there the genus
enters the weight alone, while
the covers of Section~\ref{sec:ex:elliptic} have one topology and differ in how they wrap the target. At first
order the weight of a class has three factors (Remark~\ref{rem:weights}): the number of its minimal surfaces,
signed and counted by Euler characteristic when they form a continuous family; the inverse order of the
reparametrisations which fix a multiple cover; and a factor from the directions transverse to the minimal
surface, where the theory has them. In the gauge theories the count carries the power $N^{\chi}$, with $\chi$ the
Euler characteristic of the surface.

In most cases the scales $\mu_{a}$ are the areas of calibrated or otherwise explicit minimal surfaces. The
exceptions are stated where they occur: the
lattice theories of Sections~\ref{sec:ex:lattice2} and~\ref{sec:ex:latticed}, where the sum is over discrete
skeletons of plaquettes and the Fisk measure, which is a measure on continuum surfaces, enters as the dressing of
each skeleton by one sheet, with the number of plaquettes of the skeleton as the scale of the sheet.
The weights are read off from the theory's exact
answer.

The steps are the same in every example.
\begin{enumerate}
\item Identify the space in which the surfaces live, and its compactified directions.
\item Identify the classes $a$, by the topology of the surface and by how it wraps the compactified directions,
and the minimal surface in each, with area $\mu_{a}$ (Equation~\eqref{eq:mua}).
\item Identify the tension $T$ conjugate to area, with its units.
\item Read off the weights $w_{a}$ from the exact answer, separating them from the excess law of each class.
\item Write the exact answer as $\sum_{a}w_{a}e^{-T\mu_{a}}$, or, where the deformations of a class are resolved, as
$\sum_{a}e^{-T\mu_{a}}\Phi_{a}(T)$, with $\Phi_{a}$ the transform of the excess law of class $a$
(Section~\ref{sec:ex:latticed}).
\item Insert the Fisk measure: $e^{-T\mu_{a}}=\mathfrak{E}_{\mu_{a}}(T)$ by Proposition~\ref{prop:sheet}.
\item Rearrange as a sum over minimal surfaces, by Theorem~\ref{thm:mixture}:
\[
\sum_{a}w_{a}\,\mathfrak{E}_{\mu_{a}}(T)=\sum_{a}\frac{2w_{a}}{\pi\mu_{a}T}\int_{0}^{\infty}f_{\mu_{a}}(A)\sin(TA)\,dA .
\]
\end{enumerate}

Table~\ref{tab:examples} summarises the examples.

\begin{table}[h]
\centering
\footnotesize
\begin{tabular}{>{\raggedright\arraybackslash}p{3.2cm}>{\raggedright\arraybackslash}p{3.0cm}>{\raggedright\arraybackslash}p{2.2cm}>{\raggedright\arraybackslash}p{2.5cm}>{\raggedright\arraybackslash}p{1.9cm}}
\hline
Theory & Surfaces and classes & Scales $\mu_{a}$ & Weights $w_{a}$ & Regime\\
\hline
$d$-dim.\ lattice Yang--Mills, large $N$ (\ref{sec:ex:latticed}) & skeletons of plaquettes, each dressed by one Fisk sheet: embedded disks, and disks through cycles & number of plaquettes of the skeleton & signed number of maps on the skeleton & strong coupling\\
2D lattice Yang--Mills, large $N$, and its continuum limit (\ref{sec:ex:lattice2}) & skeletons of plaquettes, each dressed by one Fisk sheet: the gluings of the enclosed plaquettes & number of plaquettes of the skeleton, $na_{\ell}$ for $\ell^{n}$ & $1$; for $\ell^{n}$, the signed number of gluings & Wilson action, all real $\beta$ (formal); every coupling in the form of Eq.~\eqref{eq:dressed}\\
Elliptic curve (\ref{sec:ex:elliptic}) & tori covering a flat torus; classes by degree $m$ & $mA_{0}$ & $\sigma_{1}(m)/m$ & all $T>0$\\
Resolved conifold (\ref{sec:ex:conifold}) & covers of $\mathbb{P}^{1}$; classes by degree $n$ & $nA_{0}$ & $n^{-3}$ at genus $0$ & all $T>0$\\
Local $\mathbb{P}^{2}$ (\ref{sec:ex:localp2}) & curves in $\mathbb{P}^{2}$; classes by degree and cover; the genus enters the weight & $kdA_{0}$ & Gopakumar--Vafa, signed & $T$ large\\
Selberg trace formula, hyperboloid model \cite{odwyer2023geometric} (\ref{sec:ex:selberg}) & closed geodesics ($p=1$); classes $[\gamma]$ & $\ell(\gamma)$ & $\ell_{0}/(2\sinh\frac{\ell}{2})$ & $m>\frac12$\\
Quenched minisuperspace hypersurfaces (\ref{sec:ex:ansoldi}) & $p$ dimensional hypersurfaces in $\R^{p+1}$; one class & extremal volume $\mu_{\min}$ & $1$; one sheet, $\gamma=\frac{p+2}{2}$ & all $E>0$; flat extremal body\\
\hline
\end{tabular}
\caption{The exact equivalences of this section.}
\label{tab:examples}
\end{table}

To the list of Table~\ref{tab:examples} should be added the single-sheet equivalences of
Section~\ref{sec:fisklaw}: the loop space propagator of Ansoldi et al.\ (Equation~\eqref{eq:thm1}, a single
sheet of scale $\sqrt{b/2}$), and the JT disk and the degenerate tail of the two-point tachyon amplitude at
$D=4$ shown in \cite{odwyer2026extendedbodypropagators}.

\subsection{The Selberg trace formula: the one dimensional theory}\label{sec:ex:selberg}

\leavevmode
\exhead{Where it arises.} The spectral theory of compact hyperbolic surfaces. The Selberg trace formula
relates the spectrum of the Laplacian to the lengths of closed geodesics
\cite{selberg1956harmonic,mckean1972selberg,hejhal1976selberg}, and it is the exact prototype of the
Gutzwiller trace formula of quantum chaos. In the language of this paper it is the one dimensional theory
on a target with compactified directions, read through the method of images, and the images are those of the
foliation of flat space by hyperboloids of \cite{odwyer2023geometric}, after a transform in the index of the
leaves (Equation~\eqref{eq:mellin}).

\exhead{Imported equations.} The product formula for the Selberg zeta function, Eq.~(238) of
\cite{marklof2004selberg} (\href{https://ar5iv.labs.arxiv.org/html/math/0407288\#Ch0.E238}{link}),
\[
Z(s)=\prod_{\gamma\in H_{*}}\prod_{m=0}^{\infty}\big(1-e^{-\ell_{\gamma}(s+m)}\big),
\]
the product running over the primitive classes $H_{*}$, with $\ell_{\gamma}$ the length of the closed geodesic; and the
hyperbolic term of Selberg's trace formula, Eq.~(182) there (\href{https://ar5iv.labs.arxiv.org/html/math/0407288\#Ch0.E182}{link}),
\[
\sum_{\gamma\in H_{*}}\sum_{n=1}^{\infty}\frac{\ell_{\gamma}\,g(n\ell_{\gamma})}{2\sinh(n\ell_{\gamma}/2)},
\]
for a test function $g$, the spectral parameter $\rho_{j}$ being related to the Laplace eigenvalues by
$\lambda_{j}=\rho_{j}^{2}+\frac14$ (Eq.~(173), \href{https://ar5iv.labs.arxiv.org/html/math/0407288\#Ch0.E173}{link}). Below we write $\gamma_{0}$ for a primitive class and
$\ell(\gamma_{0})=\ell_{\gamma_{0}}$.

\exhead{In the Fisk measure.} Let $X=\Gamma\backslash\mathbb{H}^{2}$ be a compact hyperbolic
surface of curvature $-1$, with $\Delta$ its Laplace--Beltrami operator, $-\Delta\ge0$.
\begin{enumerate}
\item The bodies are paths ($p=1$) on $X$, lifted to $\mathbb{H}^{2}$, which is realised as each leaf of the
hyperboloid model of \cite{odwyer2023geometric}.
\item The classes are the nontrivial conjugacy classes $[\gamma]$ of $\Gamma$, equivalently the free homotopy
classes of closed curves. The minimal curve in each is the unique closed geodesic, of length $\ell(\gamma)$.
Write $\ell_{0}(\gamma)$ for the length of the primitive geodesic of which it is a multiple.
\item The mass is $m$, with $s=\frac12+m$, for the operator $-\Delta-\frac14+m^{2}$. Lengths are in units of the
curvature radius, and the physical mass squared is $m^{2}-\frac14$.
\item $w_{\gamma}=\ell_{0}(\gamma)/(2\sinh\frac{\ell(\gamma)}{2})$. The factor $\ell_{0}$ is the
position along the geodesic, and $\big(2\sinh\frac{\ell}{2}\big)^{-1}$ is the integral across it.
\item With $Z$ the Selberg zeta function, for $m>\frac12$,
\begin{equation}\label{eq:selberg}
\frac{1}{2m}\frac{Z'}{Z}\Big(\frac12+m\Big)=\sum_{[\gamma]}\frac{\ell_{0}(\gamma)}{2\sinh\frac{\ell(\gamma)}{2}}\,
G^{(1)}\big(m,\ell(\gamma)\big),\qquad
G^{(1)}(m,r)=\frac{e^{-mr}}{2m}=\frac12\,\Lap|^{m}_{L}\big[\mathbf{1}_{L\ge r}\big].
\end{equation}
\item[6--7.] $G^{(1)}$ is the propagator of Theorem C at $d=1$:
$(2\pi)^{-\frac12}(m/r)^{-\frac12}K_{-\frac12}(mr)=e^{-mr}/(2m)$. Its length law is supported on $L\ge r$,
the threshold sitting at the minimal length, which is the one dimensional counterpart of
Proposition~\ref{prop:sheet}.
\end{enumerate}
\exhead{Derivation of Equation~\eqref{eq:selberg}.} Taking the logarithmic derivative and expanding $x/(1-x)=\sum_{j\ge1}x^{j}$, for $s>1$, where all the
series converge absolutely,
\[
\frac{Z'}{Z}(s)=\sum_{\gamma_{0}}\sum_{k\ge0}\frac{\ell(\gamma_{0})e^{-(s+k)\ell(\gamma_{0})}}{1-e^{-(s+k)\ell(\gamma_{0})}}
=\sum_{\gamma_{0}}\sum_{j\ge1}\ell(\gamma_{0})\sum_{k\ge0}e^{-j(s+k)\ell(\gamma_{0})}
=\sum_{\gamma_{0}}\sum_{j\ge1}\frac{\ell(\gamma_{0})\,e^{-js\ell(\gamma_{0})}}{1-e^{-j\ell(\gamma_{0})}} .
\]
The pairs $(\gamma_{0},j)$ are the classes $[\gamma]=[\gamma_{0}^{j}]$, with $\ell(\gamma)=j\ell(\gamma_{0})$ and
$\ell_{0}(\gamma)=\ell(\gamma_{0})$, and $e^{-s\ell}/(1-e^{-\ell})=e^{-(s-\frac12)\ell}/\big(2\sinh\frac{\ell}{2}\big)$. Hence
$\frac{Z'}{Z}(s)=\sum_{[\gamma]}\ell_{0}(\gamma)e^{-(s-\frac12)\ell(\gamma)}/\big(2\sinh\frac{\ell(\gamma)}{2}\big)$, and at
$s=\frac12+m$, dividing by $2m$ and writing $e^{-m\ell}/(2m)=G^{(1)}(m,\ell)$, this is Equation~\eqref{eq:selberg}.
Equivalently, the right hand side of Equation~\eqref{eq:selberg} is the hyperbolic term above evaluated at
$g(u)=e^{-m|u|}/(2m)=G^{(1)}(m,|u|)$, the class of $\gamma_{0}^{n}$ having $\ell_{0}=\ell_{\gamma_{0}}$ and $\ell=n\ell_{\gamma_{0}}$;
with $\lambda_{j}=\rho_{j}^{2}+\frac14$, the operator $-\Delta-\frac14+m^{2}$ has eigenvalues $\rho_{j}^{2}+m^{2}$.

The weight is explained by the transverse reduction
\begin{equation}\label{eq:transverse}
\int_{-\infty}^{\infty}\cosh\varrho\;G_{\mathbb{H}^{2}}\big(d(\varrho)\big)\,d\varrho
=\frac{G^{(1)}(m,\ell)}{2\sinh\frac{\ell}{2}},\qquad
\cosh d(\varrho)=\cosh^{2}\!\varrho\,\cosh\ell-\sinh^{2}\!\varrho,
\end{equation}
where $G_{\mathbb{H}^{2}}(d)=\frac{1}{2\pi}Q_{s-1}(\cosh d)$ is the Green function of
$-\Delta-s(1-s)$ on $\mathbb{H}^{2}$ at hyperbolic distance $d$, $Q_{s-1}$ is the Legendre function of the second
kind, $\varrho$ is the signed distance from the axis of $\gamma$, and $d(\varrho)$ is the distance by which $\gamma$,
a translation of length $\ell=\ell(\gamma)$ along its axis, moves a point at distance $\varrho$ from the axis. It enters
as follows. In the derivation of \cite{marklof2004selberg} the sum over a conjugacy class is unfolded to an integral
over the hyperbolic cylinder obtained by quotienting $\mathbb{H}^{2}$ by the primitive element (Eq.~(183),
\href{https://ar5iv.labs.arxiv.org/html/math/0407288\#Ch0.E183}{link}), and the integral over that cylinder produces the factor $\ell/(2\sinh(n\ell/2))$ of Eq.~(147)
(\href{https://ar5iv.labs.arxiv.org/html/math/0407288\#Ch0.E147}{link}): the length $\ell_{0}$ along the axis, times the integral across it. The class therefore
contributes $\ell_{0}(\gamma)$ times the left hand side of Equation~\eqref{eq:transverse}.

To prove Equation~\eqref{eq:transverse}, use the representation
\begin{equation}\label{eq:heine}
Q_{\nu}(\cosh d)=\int_{d}^{\infty}\frac{e^{-(\nu+\frac12)L}}{\sqrt{2\cosh L-2\cosh d}}\,dL,\qquad \nu>-1,\ d>0 .
\end{equation}
It follows from $Q_{\nu}(x)=\int_{0}^{\infty}\big(x+\sqrt{x^{2}-1}\cosh t\big)^{-\nu-1}dt$ for $x>1$, which is
\href{https://dlmf.nist.gov/14.12.E6}{Eq.~14.12.6} of \cite{dlmf} at $\mu=0$, the function there being $Q_{\nu}/\Gamma(\nu+1)$ \cite[\S14.3(ii)]{dlmf}, by the
substitution $e^{L}=\cosh d+\sinh d\cosh t$, under which $t\in(0,\infty)$ becomes $L\in(d,\infty)$,
$e^{L}dL=\sinh d\,\sinh t\,dt$, and
$\sinh d\,\sinh t=\big((e^{L}-\cosh d)^{2}-\sinh^{2}d\big)^{1/2}=e^{L/2}\big(2\cosh L-2\cosh d\big)^{1/2}$. With
$\nu=s-1$, so that $\nu+\frac12=m$,
\[
G_{\mathbb{H}^{2}}(d)=\frac{1}{2\pi}\int_{d}^{\infty}e^{-mL}\big(2\cosh L-2\cosh d\big)^{-1/2}dL .
\]
Now $2\cosh L-2=4\sinh^{2}\frac{L}{2}$, and $2\cosh d(\varrho)-2=2\cosh^{2}\varrho\,(\cosh\ell-1)=4\sinh^{2}\frac{\ell}{2}\cosh^{2}\varrho$.
Put $u=2\sinh\frac{\ell}{2}\sinh\varrho$ and, for $L>\ell$, $c^{2}=4\sinh^{2}\frac{L}{2}-4\sinh^{2}\frac{\ell}{2}$. Then
\[
2\cosh L-2\cosh d(\varrho)=c^{2}-u^{2},\qquad \cosh\varrho\,d\varrho=\frac{du}{2\sinh\frac{\ell}{2}} .
\]
The integrand of the left hand side of Equation~\eqref{eq:transverse}, written with the representation above, is
nonnegative, so the integrals over $\varrho$ and $L$ may be exchanged. For fixed $L$, the integral over $\varrho$ is
\[
\int_{-\infty}^{\infty}\cosh\varrho\,\big(2\cosh L-2\cosh d(\varrho)\big)_{+}^{-1/2}\,d\varrho
=\frac{1}{2\sinh\frac{\ell}{2}}\int_{-c}^{c}\frac{du}{\sqrt{c^{2}-u^{2}}}=\frac{\pi}{2\sinh\frac{\ell}{2}}
\]
when $L>\ell$, and $0$ when $L\le\ell$, since then $2\cosh L-2\cosh d(\varrho)\le0$ for every $\varrho$. Hence the left hand
side of Equation~\eqref{eq:transverse} is
$\frac{1}{2\pi}\cdot\frac{\pi}{2\sinh\frac{\ell}{2}}\int_{\ell}^{\infty}e^{-mL}dL=\frac{e^{-m\ell}}{2m}\cdot\frac{1}{2\sinh\frac{\ell}{2}}$,
which is the right hand side. The two dimensional propagator, integrated across a
closed geodesic, is the author's one dimensional propagator along it times $\big(2\sinh\frac{\ell}{2}\big)^{-1}$;
for $\ell$ small against the curvature radius, $2\sinh\frac{\ell}{2}\to\ell$, and the weight tends to
$\ell_{0}/\ell$, its flat value. The identity is the hyperbolic orbital integral of the trace formula \cite{mckean1972selberg}.

\exhead{The foliation of flat space.} The kernel $G_{\mathbb{H}^{2}}$ is itself a transform of the image sum of
\cite{odwyer2023geometric}, and this is the picture we keep. There $\R^{2}\times\R$, with coordinates $(t,x,y)$
and the Minkowski metric, is foliated by the hyperboloids
\[
\mathcal{H}_{t_{0}}=\Big\{(t,x,y)\;\Big|\;t-t_{0}+1=\sqrt{1+x^{2}+y^{2}}\Big\},
\]
each of which carries the metric of $\mathbb{H}^{2}$; $\Gamma$ acts on every leaf by isometries, and the
propagator on the quotient is a sum of flat propagators from the source to the lifts of the target. Let
$K^{\mathrm{free}}(\vx,\vec{y})=\frac{1}{2\pi\tau}$ when $\vec{y}$ lies in the future light cone of $\vx$ at proper
time $\tau$, and $0$ otherwise: the flat propagator of \cite{odwyer2023geometric} at zero mass in $2+1$
dimensions. Place the source $\vx$ at the apex $(0,0,0)$ of $\mathcal{H}_{0}$, and let $\vec{y}_{t_{0}}$ be the
point of $\mathcal{H}_{t_{0}}$ at hyperbolic distance $d$ from the apex of that leaf, in a fixed direction. Then
\begin{equation}\label{eq:mellin}
\begin{split}
G_{\mathbb{H}^{2}}(d)&=\int_{0}^{1}(1-t_{0})^{m-\frac12}\,K^{\mathrm{free}}(\vx,\vec{y}_{t_{0}})\,dt_{0}\\
&=\frac{1}{2\pi}\,\Lap|^{m}_{L}\Big[\big(2\cosh L-2\cosh d\big)_{+}^{-\frac12}\Big],\qquad L=-\log(1-t_{0}),
\end{split}
\end{equation}
To see this, put $\sigma=1-t_{0}$ and $L=-\log\sigma$. The point $\vec{y}_{t_{0}}=(t_{0}-1+\cosh d,\sinh d,0)$ lies on
$\mathcal{H}_{t_{0}}$, at hyperbolic distance $d$ from its apex $(t_{0},0,0)$, and the squared proper time from
$\vx=(0,0,0)$ to it is
\[
\tau^{2}=(t_{0}-1+\cosh d)^{2}-\sinh^{2}d=\sigma^{2}-2\sigma\cosh d+1=\sigma\big(2\cosh L-2\cosh d\big),
\]
using $\sigma+\sigma^{-1}=2\cosh L$. So $\vec{y}_{t_{0}}$ is timelike to $\vx$ exactly when $\sigma<e^{-d}$, that is
$L>d$, and it then lies in the future of $\vx$, its time coordinate $\cosh d-\sigma$ being positive. There
$K^{\mathrm{free}}(\vx,\vec{y}_{t_{0}})=(2\pi)^{-1}\sigma^{-1/2}(2\cosh L-2\cosh d)^{-1/2}$, and $dt_{0}=\sigma\,dL$, so
\[
(1-t_{0})^{m-\frac12}K^{\mathrm{free}}(\vx,\vec{y}_{t_{0}})\,dt_{0}=\frac{1}{2\pi}\,e^{-mL}\big(2\cosh L-2\cosh d\big)^{-1/2}\,dL ,
\]
which gives the second line of Equation~\eqref{eq:mellin}; by Equation~\eqref{eq:heine} with $\nu=m-\frac12$ it is
$G_{\mathbb{H}^{2}}(d)$.
Applied to each lift of the target,
Equation~\eqref{eq:mellin} carries the image sum of \cite{odwyer2023geometric}, without its division by the
number of lifts, to the image sum of $G_{\mathbb{H}^{2}}$ term by term, so the classes $[\gamma]$ are the deck
lifts of that construction. The index of the leaves is the length. Under $L=-\log(1-t_{0})$ the light cone
condition $t_{0}\ge1-e^{-d}$ of a lift is the threshold $L\ge d$ of its length law, and
$\big(2\cosh L-2\cosh d\big)^{-\frac12}_{+}$ is the hyperbolic counterpart of the law
$\rho^{0}_{L}=(L^{2}-r^{2})^{-\frac12}_{+}$ of Equation~\eqref{eq:rho}, whose transform is the flat two
dimensional propagator $\frac{1}{2\pi}K_{0}(mr)$. The weight is the Jacobian of the foliation. A point at
distance $\varrho$ from the axis of $\gamma$ and its image on the same leaf are joined in $\R^{2}\times\R$ by a
spacelike chord of length $2\sinh\frac{\ell}{2}\cosh\varrho$. Indeed, take the axis in the plane $y=0$ of the unit
hyperboloid and $\gamma$ the boost of rapidity $\ell$ in the $(t,x)$ plane. A point at distance $\varrho$ from the axis
is $P=(\cosh\varrho\cosh r,\cosh\varrho\sinh r,\sinh\varrho)$ for some $r$, and $\gamma P$ differs from it only by
$r\mapsto r+\ell$, so $(P-\gamma P)^{2}=\cosh^{2}\varrho\,(2\cosh\ell-2)=4\sinh^{2}\frac{\ell}{2}\cosh^{2}\varrho$ in the
Minkowski metric; each leaf is a translate of the unit hyperboloid, and translation does not change the chord. In the flat coordinate
$u=2\sinh\frac{\ell}{2}\sinh\varrho$ across the axis the chord is $\big(4\sinh^{2}\frac{\ell}{2}+u^{2}\big)^{1/2}$,
and $\cosh\varrho\,d\varrho=du/\big(2\sinh\frac{\ell}{2}\big)$. Integrated across the axis, as in the proof of Equation~\eqref{eq:transverse}, the class contributes
$\frac12\mathbf{1}_{L\ge\ell}/\big(2\sinh\frac{\ell}{2}\big)$ to the law of $L$, which the transform carries to
$G^{(1)}(m,\ell)/\big(2\sinh\frac{\ell}{2}\big)$: the length law of $G^{(1)}$ is the light cone condition on the
axis, and $\big(2\sinh\frac{\ell}{2}\big)^{-1}$ is the Jacobian of the chord. Three conditions are used. The
source sits at the apex, which a conjugation of $\Gamma$ arranges; the flat kernel is massless, the mass
entering only through the transform; and the image sum is not divided by the number of lifts in the light
cone.

\exhead{Geometric origin of the weights.}

Each class contains exactly one minimal curve, the closed geodesic, so the count is $1$, and the weight
is that count times the factors met in the closed surface examples. If $\gamma=\gamma_{0}^{k}$ covers a
primitive geodesic $k$ times, then $\ell_{0}=\ell/k$. The factor $\ell$ is the length of the family of
translations along the geodesic, which move the base point of the closed curve without changing the curve; the
factor $\frac1k$ is the order of the rotations of a $k$-fold cover which fix it, as $\frac1m$ for the torus
and $\frac1n$ for the conifold. The factor $\big(2\sinh\frac{\ell}{2}\big)^{-1}=|\det(1-P_{\gamma})|^{-1/2}$,
with $P_{\gamma}$ the linearised Poincar\'e map of the geodesic, of eigenvalues $e^{\pm\ell}$, is the Jacobian
of the flat coordinate across the geodesic in the hyperboloid model of \cite{odwyer2023geometric}; in the Gutzwiller formula it appears as the
fluctuation determinant. It does not count further paths, which the one dimensional measure already contains,
and it is the one factor which a law concentrated at the minimal length does not supply
(Remark~\ref{rem:weights}).

\exhead{Status.} Exact for $m>\frac12$, and by analytic continuation of $Z$ beyond.

\subsection{The resolved conifold}\label{sec:ex:conifold}

\leavevmode
\exhead{Where it arises.} Type IIA strings on the resolved conifold, the total space of
$\mathcal{O}(-1)\oplus\mathcal{O}(-1)\to\mathbb{P}^{1}$. Its genus zero free energy is the multicover formula
of Candelas et al.\ and of Aspinwall and Morrison \cite{candelas1991pair,aspinwall1993topological}; the
higher genus terms were computed by Faber and Pandharipande \cite{faber2000hodge}; and the all-genus
answer is the Gopakumar--Vafa formula \cite{gopakumar1998mtheory1,gopakumar1998mtheory2}. At large $N$ it is
the dual of $U(N)$ Chern--Simons theory on $S^{3}$ \cite{gopakumar1999gauge}.

\exhead{Imported equation.} Eq.~(3.7) of \cite{gopakumar1999gauge} (\href{https://ar5iv.labs.arxiv.org/html/hep-th/9811131\#S3.E7}{link}), the genus zero free
energy of the resolved conifold with K\"ahler parameter $t$ and string coupling $g_{s}$ ($m$ there is an integer):
\[
F_{0}=\frac{1}{g_{s}^{2}}\Big[-\zeta(3)+\frac{\pi^{2}}{6}t+i\big(m+\tfrac14\big)\pi t^{2}-\frac{t^{3}}{12}+\sum_{n}\frac{e^{-nt}}{n^{3}}\Big].
\]

\exhead{In the Fisk measure.}
\begin{enumerate}
\item The target is the resolved conifold, whose compact cycle is the $\mathbb{P}^{1}$, of area
$A_{0}=\int_{\mathbb{P}^{1}}\omega$ for the K\"ahler form $\omega$.
\item The classes are the degrees $n\ge1$ of maps onto the $\mathbb{P}^{1}$. The minimal surface of degree $n$ is an
$n$-fold holomorphic cover, which is calibrated, with area $\mu_{n}=nA_{0}$.
\item $T=1/(2\pi\alpha')$, with $t=TA_{0}$.
\item $w_{n}=n^{-3}$, in units of $g_{s}^{-2}$.
\item[5--7.] The polynomial in $t$ is the classical part, which carries no surface; the remaining sum is
\[
g_{s}^{2}F_{0}^{\mathrm{inst}}=\sum_{n\ge1}n^{-3}e^{-nt}=\sum_{n\ge1}n^{-3}e^{-nA_{0}T}=\sum_{n\ge1}n^{-3}\,\mathfrak{E}_{nA_{0}}(T).
\]
\end{enumerate}
Here $\sum_{n}|w_{n}|/\mu_{n}<\infty$, so Equation~\eqref{eq:mixture2} holds with $p=\sum_{n}n^{-4}A_{0}^{-1}f_{nA_{0}}$. At genus
$g\ge2$ the instanton part of Eq.~(3.13) of \cite{gopakumar1999gauge} (\href{https://ar5iv.labs.arxiv.org/html/hep-th/9811131\#S3.E13}{link}),
$-\frac{\chi_{g}}{(2g-3)!}\,g_{s}^{2g-2}\sum_{n}n^{2g-3}e^{-nt}$, with $\chi_{g}$ the constant defined there, is again a sum of
single sheets at the areas $nA_{0}$, with weights proportional to $n^{2g-3}$.

\exhead{Geometric origin of the weights.}

The resolved conifold contains one primitive minimal surface, the rigid $\mathbb{P}^{1}$, its only compact holomorphic
curve. The minimal surfaces of class $n$ are its $n$-fold covers, so at first order $w_{n}$ is $1$, the count of
primitive surfaces, times the weight of an $n$-fold cover. Part of that weight is the factor $\frac1n$ already met
for the torus: the totally ramified cover $z\mapsto z^{n}$ is fixed by the $n$ rotations $z\mapsto e^{2\pi ij/n}z$.
The remaining factor $n^{-2}$ is not a count: the $n$-fold covers are not isolated, since the $2n-2$ branch points
of a degree $n$ map move, and $n^{-3}$ is the virtual count of that family \cite{aspinwall1993topological}.

\exhead{Status.} Exact for every $T>0$ at genus zero, and at each genus $g\ge2$ by Eq.~(3.13) of
\cite{gopakumar1999gauge}.

\subsection{Local \texorpdfstring{$\mathbb{P}^{2}$}{P2}}\label{sec:ex:localp2}

\leavevmode
\exhead{Where it arises.} The local Calabi--Yau threefold $K_{\mathbb{P}^{2}}$, the total space of the
canonical bundle of $\mathbb{P}^{2}$. Its topological string amplitudes were computed by local mirror
symmetry \cite{chiang1999local,klemm1999local} and by the topological vertex \cite{aganagic2005topological},
and it engineers a five dimensional gauge theory.

\exhead{Imported equations.} The integrality formula, Eq.~(3.2) of \cite{gopakumar1998mtheory2}
(\href{https://ar5iv.labs.arxiv.org/html/hep-th/9812127\#S3.E2}{link}),
\[
F(\lambda)=\sum_{(n_{i}),\,r\ge0,\,k>0}\alpha_{r}^{(n_{i})}\,\frac{1}{k}\Big(2\sin\frac{k\lambda}{2}\Big)^{2r-2}\exp\Big[-2\pi k\Big(\sum n_{i}t_{i}\Big)\Big],
\]
in which $\lambda$ is the string coupling, $t_{i}$ are the K\"ahler parameters, and $\alpha_{r}^{(n_{i})}$ are integers counting
genus $r$ states in the class $(n_{i})$. For local $\mathbb{P}^{2}$ there is one class parameter, the degree $d$, and
the integers $n^{g}_{d}=\alpha^{(d)}_{g}$ are tabulated in Fig.~2 of \cite{klemm1999local} (\href{https://ar5iv.labs.arxiv.org/html/hep-th/9906046\#S2.F2}{link}): at
genus zero $n^{0}_{d}=3,-6,27,-192,1695$ for $d=1,\dots,5$; at genus one $n^{1}_{3}=-10$ and $n^{1}_{4}=231$; and
$n^{3}_{4}=15$.

\exhead{In the Fisk measure.}
\begin{enumerate}
\item The target is $K_{\mathbb{P}^{2}}$; the compact cycle is the $\mathbb{P}^{2}$, and $A_{0}$ is the area of a line in it.
\item The classes are degree $d$ curves of genus $g$ in $\mathbb{P}^{2}$, covered $k$ times. The minimal surface is a
holomorphic curve, calibrated, of area $kdA_{0}$.
\item $T=1/(2\pi\alpha')$, with $2\pi t=A_{0}T$, so that $\exp[-2\pi kdt]=e^{-kdA_{0}T}$.
\item $w_{g,d,k}=n^{g}_{d}\,\frac{1}{k}\big(2\sin\frac{k\lambda}{2}\big)^{2g-2}$.
\item[5--7.] Substituting into the imported formula,
\[
F=\sum_{g,d,k}w_{g,d,k}\,e^{-kdA_{0}T}=\sum_{g,d,k}w_{g,d,k}\,\mathfrak{E}_{kdA_{0}}(T).
\]
\end{enumerate}
The weights are signed, so the area law is a signed Fisk mixture. The genus one terms are holomorphic tori
in $\mathbb{P}^{2}$: minimal surfaces which are not spheres.

Gopakumar and Vafa obtain this formula from a one-loop computation over the BPS states of $M2$-branes wrapped on
the curves, the integers $\alpha_{r}$ recording the spin content of those states, and a state of content $I_{r}$
contributing only at genus $g\ge r$ \cite[Sections~2--3]{gopakumar1998mtheory2}. The genus is therefore an internal
label of one wrapped membrane, at the scale $kdA_{0}$ of its holomorphic curve, carried by the weight through
$\lambda$; it is not a stitching of separate sheets, and no stitching kernel of Section~\ref{sec:interactions}
appears. The classes are fixed by the degree and the cover, as in Table~\ref{tab:examples}.

\exhead{Geometric origin of the weights.}

Here the primitive minimal surfaces come in continuous families, and the Gopakumar--Vafa invariant is
their signed count, a continuous family being counted by its Euler characteristic. For $d=1$ the minimal
surfaces are the lines of $\mathbb{P}^{2}$, which form the dual plane, of Euler characteristic $3$ and even
dimension, giving $n^{(0)}_{1}=3$. For $d=2$ they are the conics, which form a $\mathbb{P}^{5}$, giving
$(-1)^{5}\cdot6=-6=n^{(0)}_{2}$. In general the degree $d$ curves form a $\mathbb{P}^{d(d+3)/2}$, and at the
top genus $g=\binom{d-1}{2}$ of a smooth degree $d$ curve the invariant is exactly the signed Euler
characteristic of that family: \S2.4 of \cite{klemm1999local} (\href{https://ar5iv.labs.arxiv.org/html/hep-th/9906046\#S2.SS4}{link}) records
$n^{g}_{d}=(-1)^{\dim(\mathcal{N}_{d})}(d+1)(d+2)/2$ with $\mathcal{N}_{d}=\mathbf{P}^{(d+1)(d+2)/2-1}$, that is
$n^{(g)}_{d}=(-1)^{d(d+3)/2}\big(\frac{d(d+3)}{2}+1\big)$; this gives $n^{(1)}_{3}=-10$ and $n^{(3)}_{4}=15$. The sign is an orientation of the
family, in the sense of Definition~\ref{def:odd}. Below the top genus, for example $n^{(0)}_{3}=27$, the count
is corrected by the singular curves of the family and is not the Euler characteristic of the family alone.
The factor $\frac{1}{k}\big(2\sin\frac{k\lambda}{2}\big)^{2g-2}$ is the weight of a $k$-fold cover, as for the
conifold.

\exhead{Status.} Exact as a series in $e^{-A_{0}T}$, for $T$ large enough that it converges.

\subsection{The elliptic curve}\label{sec:ex:elliptic}

\leavevmode
\exhead{Where it arises.} Closed strings with a flat two-torus as target: the genus one Gromov--Witten
theory of an elliptic curve, which is a classical example of mirror symmetry \cite{dijkgraaf1995mirror}.
The same counts of torus covers arise in the string expansion of two dimensional Yang--Mills theory on a
torus \cite{gross1993twodimensional}.

\exhead{Imported equation.} The Introduction of \cite{milanov2011gromov} (\href{https://ar5iv.labs.arxiv.org/html/1106.2321\#S1}{link}): the genus one,
degree $d$ Gromov--Witten invariants $n_{1,d}$ of an elliptic curve satisfy
\[
\exp\Big(-\sum_{d\geq1}n_{1,d}\,q^{d}\Big)=q^{-1/24}\,\eta(q),
\]
with $\eta$ Dedekind's function. By \href{https://dlmf.nist.gov/23.17.E8}{Eq.~23.17.8} of \cite{dlmf},
$\eta=q^{1/24}\prod_{n\ge1}(1-q^{n})$ in the variable $q=e^{2\pi i\tau}$ (the nome of \cite{dlmf} is the square root of
this $q$).

\exhead{In the Fisk measure.}
\begin{enumerate}
\item The target is a flat torus $E$ of area $A_{0}$, and the surfaces are genus one worldsheets mapping to
it.
\item The classes are the degrees $m\ge1$. The minimal surface of degree $m$ is a holomorphic unramified
cover, which is calibrated; its area is $\mu_{m}=mA_{0}$.
\item $T=1/(2\pi\alpha')$, with $\alpha'$ the Regge slope, and a degree $m$ surface enters as $q^{m}=e^{-mA_{0}T}$.
\item $w_{m}=n_{1,m}$.
\item[5--7.] Taking logarithms and expanding $-\ln(1-x)=\sum_{j\ge1}x^{j}/j$,
\begin{align*}
\sum_{m\ge1}n_{1,m}q^{m}&=\tfrac{1}{24}\ln q-\ln\eta(q)=-\sum_{n\ge1}\ln(1-q^{n})=\sum_{n\ge1}\sum_{j\ge1}\frac{q^{nj}}{j}\\
&=\sum_{m\ge1}q^{m}\sum_{j\mid m}\frac1j=\sum_{m\ge1}\frac{\sigma_{1}(m)}{m}\,q^{m},
\end{align*}
using $\sum_{j\mid m}\frac1j=\frac{\sigma_{1}(m)}{m}$, with $\sigma_{1}(m)$ the sum of the divisors of $m$. Hence
\[
F_{1}(T)=\sum_{m\ge1}\frac{\sigma_{1}(m)}{m}e^{-mA_{0}T}=\sum_{m\ge1}\frac{\sigma_{1}(m)}{m}\,\mathfrak{E}_{mA_{0}}(T).
\]
\end{enumerate}

\exhead{Geometric origin of the weights.}
The degree $m$ class contains $\sigma_{1}(m)$ distinct minimal surfaces. The index $m$ sublattices of $\Z^{2}$ are
the row spans of the matrices $\big(\begin{smallmatrix}a&b\\0&e\end{smallmatrix}\big)$ with $ae=m$ and $0\le b<e$, so there are
$\sum_{e\mid m}e=\sigma_{1}(m)$ of them. Each index $m$ sublattice
$\Lambda\subset\Z^{2}$ gives the unramified holomorphic cover $\mathbb{C}/\Lambda\to\mathbb{C}/\Z^{2}=E$, and covers from
distinct sublattices are not related by any reparametrisation of the worldsheet. (Composing a cover with a
translation of $E$ is a translation of the worldsheet, so it gives no new surface.) The reparametrisations
which leave a given cover unchanged are its $m$ deck transformations, the translations of the worldsheet by
$\Z^{2}/\Lambda$; they identify the surface with itself and are not distinct surfaces. Dividing by them gives
$w_{m}=\sigma_{1}(m)/m$. The flat torus has no transverse directions
inside $E$, so beyond reparametrisation the minimal surfaces have no deformations.

\exhead{Status.} Exact for every $T>0$. This is a closed surface (vacuum) amplitude; see the remark at
the end of this section.

\subsection{Two-dimensional lattice Yang--Mills theory and its continuum limit}\label{sec:ex:lattice2}

\leavevmode
\exhead{Where it arises.} This is Wilson's lattice gauge theory \cite{wilson1974confinement} in two
dimensions. At large $N$ the single plaquette integral is that of Gross, Witten, and Wadia
\cite{gross1980possible,wadia1980n}, which has a third order phase transition. Surface sum descriptions of the
theory are given in \cite{basu2018son,borga2025surface2d}; we use the second, for the Wilson action at large $N$.

\exhead{Imported equation.} Theorem~1.15 of \cite{borga2025surface2d}, Eq.~(1.16) (\href{https://arxiv.org/html/2508.13827v2\#S1.E16}{link}): for a
simple loop $\ell$ of area $a_{\ell}$, the number of plaquettes it encloses, and $\ell^{n}$ the loop wound $n$ times,
\begin{equation}\label{eq:bcs2d}
\phi(\ell^{n})=\frac{(-1)^{n+1}}{n}\binom{na_{\ell}-2}{n-1}\beta^{na_{\ell}} .
\end{equation}
Here $\phi$ is the large $N$ Wilson loop expectation of the Wilson action at inverse coupling $\beta$, written as a
surface sum; the theorem holds for every real $\beta$ as an identity of surface sums, and the sum converges for
$|\beta|\le\beta_{0}\wedge\frac12$ (Corollary~1.18 there).

\exhead{In the Fisk measure.}
\begin{enumerate}
\item The surfaces are the plaquette surfaces bounded by $\ell$ in $\Z^{2}$; there are no compactified directions. They are discrete skeletons, and are not surfaces of the measure. The Fisk measure is a measure on continuum
surfaces; it enters as the dressing of each skeleton by one sheet (Equation~\eqref{eq:dressed}), and the number of
plaquettes of the skeleton is the scale of that sheet.
\item There is one class. Its minimal surface is the set of enclosed plaquettes, with $\mu_{\min}=a_{\ell}$.
\item $T=-\ln\beta$, for $\beta>0$.
\item $w=1$.
\item[5--7.] At $n=1$ the binomial coefficient is $\binom{a_{\ell}-2}{0}=1$, so
\[
\phi(\ell)=\beta^{a_{\ell}}=e^{-Ta_{\ell}}=\mathfrak{E}_{a_{\ell}}(T).
\]
For the loop wound $n$ times, the same equation gives one sheet at the area $na_{\ell}$,
\[
\phi(\ell^{n})=w_{n}\,e^{-Tna_{\ell}}=w_{n}\,\mathfrak{E}_{na_{\ell}}(T),\qquad
w_{n}=\frac{1}{n}\cdot(-1)^{n+1}\binom{na_{\ell}-2}{n-1}.
\]
\end{enumerate}

\exhead{Geometric origin of the weights.}

The class contains exactly one minimal surface, the $a_{\ell}$ enclosed plaquettes each taken once, and $w=1$
counts it. The only deformations of it in the plane are foldings, and by Equation~\eqref{eq:bcs2d} at $n=1$ none of
them contributes. For $\ell^{n}$ we read known formulas in two steps: as a sum over discrete skeletons, each dressed
by one Fisk sheet, and then, in the continuum limit, as the interacting amplitude of
Section~\ref{sec:interactions}.

\exhead{Dressed skeletons.} Write $\operatorname{tr}=\lim_{N\to\infty}\frac1N\mathbb{E}\operatorname{Tr}$, and let
$\mathcal{W}(\ell^{n})$ be the large $N$ Wilson loop expectation of $\ell^{n}$ for whichever plaquette action is in use;
for the Wilson action and $|\beta|\le\beta_{0}\wedge\frac12$ it is $\phi(\ell^{n})$. In two dimensions the holonomy of
$\ell$ is the product $u_{1}\cdots u_{a_{\ell}}$ of the holonomies of the enclosed plaquettes, which at large $N$ are free
copies of one variable $u$ \cite{gross1980possible,voiculescu1991limit}, and the moment-cumulant formula for products of
free variables \cite[Lectures~11 and~14]{nica2006lectures} gives
\begin{equation}\label{eq:skeleton}
\mathcal{W}(\ell^{n})=\operatorname{tr}\big((u_{1}\cdots u_{a_{\ell}})^{n}\big)
=\sum_{\xi\in\Xi_{n}(\ell)}\ \prod_{B\in\xi}\varkappa_{|B|} .
\end{equation}
Here $\varkappa_{j}$ are the free cumulants of $u$, and $\Xi_{n}(\ell)$ is the set of non-crossing partitions of the
$na_{\ell}$ visits of $\ell^{n}$ to the enclosed plaquettes, taken in order, each block of which contains visits to one
plaquette; $|B|$ is the size of the block $B$. Put $T=-\ln\varkappa_{1}$, $g_{j}=\varkappa_{j}/\varkappa_{1}^{\,j}$ and
$w(\xi)=\prod_{B\in\xi}g_{|B|}$. Since the blocks of each $\xi$ contain $na_{\ell}$ visits in all, Proposition~\ref{prop:sheet}
gives
\begin{equation}\label{eq:dressed}
\mathcal{W}(\ell^{n})=\sum_{\xi\in\Xi_{n}(\ell)}w(\xi)\,\mathfrak{E}_{na_{\ell}}(T)
=\sum_{\xi\in\Xi_{n}(\ell)}\frac{2\,w(\xi)}{\pi na_{\ell}T}\int_{0}^{\infty}f_{na_{\ell}}(A)\sin(TA)\,dA .
\end{equation}
An element $\xi$ is a discrete skeleton: the enclosed region covered $n$ times, one plaquette for each visit, the sheets
of each block joined at the plaquette they share. We call it a \emph{gluing}; a block of size $j\ge2$ is a junction of
$j$ sheets with the weight $g_{j}$, and every gluing is dressed by the same Fisk sheet, of scale $na_{\ell}$. For the
Wilson action at $\beta\le\frac12$, where $\operatorname{tr}(u)=\beta$ and $\operatorname{tr}(u^{m})=0$ for $m\ge2$
\cite{gross1980possible}, the cumulants are $\varkappa_{j}=(-1)^{j-1}\mathrm{Cat}(j-1)\beta^{j}$, with
$\mathrm{Cat}(k)=(2k)!/(k!(k+1)!)$, so $T=-\ln\beta$ and the junction weights are the integers which
\cite{borga2024surface} attaches to the faces of its maps. Equation~\eqref{eq:dressed} is then Equation~\eqref{eq:bcs2d}
read as a signed count of gluings, each dressed by the one sheet:
\begin{equation}\label{eq:count}
\begin{gathered}
\phi(\ell^{n})=\sum_{\xi\in\Xi_{n}(\ell)}\Big(\prod_{B\in\xi}(-1)^{|B|-1}\mathrm{Cat}(|B|-1)\Big)\mathfrak{E}_{na_{\ell}}(T),\\
\sum_{\xi\in\Xi_{n}(\ell)}\ \prod_{B\in\xi}(-1)^{|B|-1}\mathrm{Cat}(|B|-1)=\frac{(-1)^{n+1}}{n}\binom{na_{\ell}-2}{n-1}.
\end{gathered}
\end{equation}
We have not matched the gluings with the maps of \cite{borga2024surface} one by one; the two sums are equal, and carry
the same integers at their junctions.

\exhead{Every coupling.} Equation~\eqref{eq:dressed} uses nothing about the plaquette action: at every coupling the
lattice theory is a sum over the same gluings, each dressed by the same sheet, and the coupling enters only through
$T$ and the $g_{j}$. For the Wilson action at $\beta\ge\frac12$ they follow from the moments of the Gross--Witten
density \cite{gross1980possible}.
\begin{center}
\small
\renewcommand{\arraystretch}{1.5}
\begin{tabular}{llccc}
\hline
plaquette action & $T$ & $g_{2}$ & $g_{3}$ & $g_{j}$\\
\hline
Wilson, $\beta\le\frac12$ & $-\ln\beta$ & $-1$ & $2$ & $(-1)^{j-1}\mathrm{Cat}(j-1)$\\
Wilson, $\beta\ge\frac12$ & $-\ln(1-\frac{1}{4\beta})$ & $-\frac{8\beta-3}{(4\beta-1)^{2}}$ & $\frac{2(12\beta-5)}{(4\beta-1)^{3}}$ & \\
\hline
\end{tabular}
\end{center}
The junction weights are integers in the first row, leave the integers at the Gross--Witten point $T=\ln2$, and as
$T\to0$ they behave as $g_{2}=-2T+O(T^{2})$ and $g_{3}=6T^{2}+O(T^{3})$.

\exhead{From skeletons to the continuum.} Give each plaquette the area $\epsilon$, and write $\mathcal{A}=\epsilon a_{\ell}$
and $\mathcal{T}=T/\epsilon$, so that $Ta_{\ell}=\mathcal{T}\mathcal{A}$; the continuum limit is $\epsilon\to0$ at fixed
$\mathcal{A}$ and $\mathcal{T}$. A \emph{twist state} is a finite collection of positive integers with sum $n$, the windings
of the loops into which $\ell^{n}$ has separated, beginning with the single loop of winding $n$. A \emph{pinch} joins two
of the $c$ strands of one loop of the state and separates it into two loops of windings $j$ and $c-j$. It is a
simple branch point of the $n$-sheeted cover of the enclosed region, and a saddle of the swept area, where one loop
splits into two, a pair of pants; with the branching of order $c_{i}-1$ where each final loop of winding $c_{i}$ closes,
the total branching is $n-1$, that of a disk covering the enclosed region $n$ times, so every term is a disk. Let
$\mathcal{D}(k,n)$ be the set of sequences of $k$ successive pinches from the initial state, the words of length $k$,
which play the part of the Smirnov words $D(n,l)$ of Section~\ref{sec:cm}. A pinch of a loop of winding $c$ is a
transposition which splits a $c$-cycle, so the number of words is the number of paths of length $k$ from an $n$-cycle
in the Cayley graph of the symmetric group along which every step splits a cycle, $G_{k}(n)=n^{k-1}\binom{n}{k+1}$
\cite[Proposition~6.6]{levy2008schur}.

\begin{proposition}[The gluings become words]\label{prop:skeleton}
For the Wilson action, let $\beta\to\infty$ and $a_{\ell}\to\infty$ with $Ta_{\ell}=\mathcal{T}\mathcal{A}$ fixed. The gluings
with exactly one junction, of two sheets, at each plaquette they occupy are the words of $\mathcal{D}(k,n)$ placed at $k$
distinct plaquettes, and contribute $\sum_{k}G_{k}(n)\binom{a_{\ell}}{k}g_{2}^{k}$ to $\sum_{\xi}w(\xi)$; all other
gluings contribute a total which tends to zero. Hence
\begin{equation}\label{eq:continuum}
\mathcal{W}(\ell^{n})\longrightarrow\mathfrak{E}_{n\mathcal{A}}(\mathcal{T})\sum_{k=0}^{n-1}G_{k}(n)\,(-2\mathcal{T})^{k}\,
\frac{\mathcal{A}^{k}}{k!} .
\end{equation}
\end{proposition}
\begin{proof}
A junction of two sheets at the first occupied plaquette cuts the cyclic order of the visits into two arcs, which
contain $j$ and $n-j$ visits to each later plaquette, and no block of a non-crossing partition meets both; each arc is a
loop of winding $j$ or $n-j$ for the later plaquettes, the next junction joins two visits of one of them, and so on.
These gluings are the words, at $\binom{a_{\ell}}{k}$ choices of the occupied plaquettes, each with $w(\xi)=g_{2}^{k}$.
Every other gluing has a plaquette with a junction of three or more sheets or with two or more junctions. Since
$g_{2}=O(T)$ and $g_{j}=O(T^{2})$ for $j\ge3$, such a plaquette contributes to $|w(\xi)|$ a factor at most $c_{n}T^{2}$, and any occupied plaquette
at most $c_{n}T$; the gluings occupying $m$ plaquettes number at most $\binom{a_{\ell}}{m}b_{n}^{m}$, $b_{n}$ the number of
partitions of an $n$-element set, so these contribute at most $T\,e^{b_{n}c_{n}Ta_{\ell}}\to0$, while
$\binom{a_{\ell}}{k}g_{2}^{k}\to(-2\mathcal{T}\mathcal{A})^{k}/k!$ since $g_{2}=-2T+O(T^{2})$. The bound $g_{j}=O(T^{2})$
holds for $j=3$ by the table, and for $j\ge4$ because $\varkappa_{j}$ is
also the $j$th cumulant of $u-1$ \cite[Lecture~11]{nica2006lectures}, a combination of the moments
$\operatorname{tr}((u-1)^{m})$, which are at most $(2/\beta)^{m/2}$ on the support of the Gross--Witten density.
\end{proof}

The words carry a polytope. Sweep the enclosed region in the order in which the holonomy of $\ell$ takes its
plaquettes; the pinches of a word $c$ sit at swept areas $x_{1}<\dots<x_{k}$, and $\lambda_{0}=x_{1}$,
$\lambda_{i}=x_{i+1}-x_{i}$, $\lambda_{k}=\mathcal{A}-x_{k}$ are the areas which the surface sweeps in its successive twist
states. They range over the simplex $P(\mathcal{A},c)=\{\lambda\in\R^{k+1}_{+}:\sum_{i}\lambda_{i}=\mathcal{A}\}$, of volume
$\mathcal{A}^{k}/k!$ in $x_{1},\dots,x_{k}$, the path polytope of Equation~\eqref{eq:polytope} in its thin form, and since
the surface has $n$ sheets in every twist state,
\begin{equation}\label{eq:polyform}
\lim\mathcal{W}(\ell^{n})=\sum_{k=0}^{n-1}(-2\mathcal{T})^{k}\sum_{c\in\mathcal{D}(k,n)}\int_{P(\mathcal{A},c)}
\prod_{i=0}^{k}e^{-n\mathcal{T}\lambda_{i}}\,d\lambda .
\end{equation}
On the lattice the words at $k$ distinct plaquettes are the points of $P(\mathcal{A},c)$ with every $x_{i}$ a multiple of
$\epsilon$, each carrying $-2\mathcal{T}\epsilon$ per pinch, as the paths of the checkerboard carry a factor of the spacing
for each change of direction \cite[Problem~2-6]{feynman_hibbs_styer_2017}; the other gluings are the coincidences. In the
Laplace transform from $\mathcal{A}$ to $z$ each of the $k+1$ lengths contributes $(z+n\mathcal{T})^{-1}$ and each pinch
$-2\mathcal{T}$, as each step of a path contributes $m/z_{j}$ in the proof of Proposition~\ref{prop:dirac}. What remained
discrete on the lattice, the gluing, has become a word together with a polytope of lengths.

\exhead{The known continuum value.} In continuum two-dimensional Yang--Mills theory, whose plaquette weight is
Migdal's heat kernel, invariant under subdivision \cite{migdal1975recursion,witten1991quantum}, the holonomy of a simple
loop enclosing the area $\mathcal{A}$ is a Brownian motion on $U(N)$ run for a time $\lambda\mathcal{A}$, $\lambda$ the
coupling \cite{levy2010markovian}. As $N\to\infty$ it converges to the free unitary Brownian motion $u_{\lambda\mathcal{A}}$
\cite{biane1997free}, \cite[Theorem~7.3]{levy2008schur}, whose moments are \cite{biane1997free}, \cite[Eq.~(44)]{levy2008schur}
\begin{equation}\label{eq:biane}
\operatorname{tr}(u_{t}^{n})=e^{-\frac{nt}{2}}\sum_{k=0}^{n-1}\frac{(-t)^{k}}{k!}\,n^{k-1}\binom{n}{k+1}.
\end{equation}
At $n=1$ this is $e^{-\lambda\mathcal{A}/2}=\mathfrak{E}_{\mathcal{A}}(\mathcal{T})$ for $\lambda=2\mathcal{T}$, and at $t=2\mathcal{T}\mathcal{A}$
it is the right hand side of Equation~\eqref{eq:continuum} for every $n$. The limit of the dressed skeletons is
therefore the known continuum Wilson loop of $\ell^{n}$, with the tension of the sheet half the coupling of the
continuum theory.
    
\exhead{The interacting amplitude.} Section~\ref{sec:interactions} describes the interacting amplitude of the
measure: sheets, stitched at vertices which each carry a coupling, the positions of the vertices integrated with
Lebesgue measure in the variable in which the shadow is additive. In the plane the shadow is the signed area, and a
loop of winding $c$ which sweeps the area $\lambda$ has the sheet $\mathfrak{E}_{c\lambda}(\mathcal{T})$. Let a pinch carry a
coupling $g$, and let the $i$th twist state of a word $c$ have loops of windings $c_{i,1},\dots,c_{i,r_{i}}$. Since
$\mathfrak{E}_{\mu}\mathfrak{E}_{\nu}=\mathfrak{E}_{\mu+\nu}$ and $\sum_{r}c_{i,r}=n$,
\begin{equation}\label{eq:string}
\mathcal{W}_{g}(\ell^{n}):=\sum_{k=0}^{n-1}g^{k}\sum_{c\in\mathcal{D}(k,n)}\int_{P(\mathcal{A},c)}\prod_{i=0}^{k}\prod_{r=1}^{r_{i}}
\mathfrak{E}_{c_{i,r}\lambda_{i}}(\mathcal{T})\,d\lambda
=\mathfrak{E}_{n\mathcal{A}}(\mathcal{T})\sum_{k=0}^{n-1}G_{k}(n)\,\frac{(g\mathcal{A})^{k}}{k!} ,
\end{equation}
which by Equation~\eqref{eq:continuum} is the continuum limit of the lattice theory for every $n$ if and only if
\begin{equation}\label{eq:coupling}
g=-2\mathcal{T}.
\end{equation}
Separating a word at its first pinch,
\begin{equation}\label{eq:areaeq}
\partial_{\mathcal{A}}\mathcal{W}_{g}(\ell^{n})=-n\mathcal{T}\,\mathcal{W}_{g}(\ell^{n})
+\frac{gn}{2}\sum_{j=1}^{n-1}\mathcal{W}_{g}(\ell^{j})\,\mathcal{W}_{g}(\ell^{n-j}),
\end{equation}
the sheet advancing and the loop separating in two; at $g=-2\mathcal{T}$ the right hand side is $-\mathcal{T}$ for each
ordered pair of the $n$ strands, the $n$ pairs of a strand with itself giving the tension and the $n(n-1)$ pairs of
distinct strands the pinches.

The integral over $P(\mathcal{A},c)$ measures the positions of the pinches as Proposition~\ref{prop:stitch} measures the
position of a seam. For the
planar sheet $e^{-\mathcal{T}|B|}$, in the variables of Equation~\eqref{eq:stitchlaw},
\begin{equation}\label{eq:planestitch}
\int_{\R}e^{-\mathcal{T}|B_{1}|}\,e^{-\mathcal{T}|B-B_{1}|}\,dB_{1}
=e^{-\mathcal{T}\mu}\Big(\int_{0}^{\mu}dA_{1}+2\int_{0}^{\infty}e^{-\mathcal{T}\Delta}\,\frac{d\Delta}{2}\Big)
=\Big(\mu+\frac{1}{\mathcal{T}}\Big)e^{-\mathcal{T}\mu},\qquad\mu=|B| .
\end{equation}
The first term is the seam at a position uniform on $[0,\mu]$, the Lebesgue measure $d\lambda$ of
Equation~\eqref{eq:string}; the second is the excess, which in the plane can only come from the two ends, at which one
half folds back over the other.

\exhead{What is imposed.} Three things in Equations~\eqref{eq:string} and~\eqref{eq:coupling} are imposed and not
derived from Definition~\ref{def:measure}.
\begin{enumerate}
\item[(i)] \emph{No folds.} Equation~\eqref{eq:string} keeps the first term of Equation~\eqref{eq:planestitch} only. If
instead each loop of winding $c$ is given the weight $e^{-c\mathcal{T}|x'-x|}$ between its creation at swept area $x$ and
its next pinch, or the boundary, at $x'$, and every pinch position is integrated over $\R$, the amplitude of $\ell^{2}$
becomes $\mathfrak{E}_{2\mathcal{A}}(\mathcal{T})(1+g\mathcal{A}+\frac{g}{2\mathcal{T}})$, which at $g=-2\mathcal{T}$ is
$-2\mathcal{T}\mathcal{A}\,\mathfrak{E}_{2\mathcal{A}}(\mathcal{T})$ against $(1-2\mathcal{T}\mathcal{A})\mathfrak{E}_{2\mathcal{A}}(\mathcal{T})$
for the lattice. The absence of folds is the law of the excess concentrated at zero of Remark~\ref{rem:shifted}; the
measure of Definition~\ref{def:measure}, whose area is unsigned, gives a fold a positive weight.
\item[(ii)] \emph{The coupling.} Neither the sign nor the factor $2$ of Equation~\eqref{eq:coupling} is derived; what
the limit shows is that the coupling is not a further parameter of the lattice theory but the tension, counted once
for each ordered pair of distinct strands of a loop.
\item[(iii)] \emph{Which strands meet.} A pinch joins two strands of one loop; a contact between strands of two
different loops does not occur. In Equation~\eqref{eq:skeleton} this is the non-crossing condition, and it holds at
large $N$ only: a join of two loops adds a handle, at order $N^{-2}$, and it is there that the full kernel of
Proposition~\ref{prop:stitch}, with its excess, would be tested.
\end{enumerate}
With these, the large $N$ theory in two dimensions is, in the continuum limit, the interacting amplitude of
Section~\ref{sec:interactions}: the dressing of the lattice gluings by the sheet is Equation~\eqref{eq:dressed}, and the
gluings themselves become the words and polytopes of Equation~\eqref{eq:polyform}.

\exhead{Status.} Exact at large $N$ for the Wilson action, as an identity of surface sums for every real $\beta$,
convergent for $|\beta|\le\beta_{0}\wedge\frac12$. Equation~\eqref{eq:dressed} is exact at large $N$ for every
plaquette action and coupling, and Proposition~\ref{prop:skeleton} gives its continuum limit. The identification
with the interacting amplitude, Equation~\eqref{eq:string}, holds under (i)--(iii) above.

\subsection{Lattice Yang--Mills theory in \texorpdfstring{$d$}{d} dimensions at large \texorpdfstring{$N$}{N}}\label{sec:ex:latticed}

\leavevmode
\exhead{Where it arises.} Cao, Park, and Sheffield wrote the Wilson loop expectations of lattice Yang--Mills theory
as sums over embedded surfaces \cite{cao2025random}. At large $N$ and strong coupling, Borga, Cao, and Shogren-Knaak
proved a surface sum formula for the Wilson loop expectation $\phi(\ell)$ of a loop $\ell$ in $\Z^{d}$
\cite{borga2024surface}, following Chatterjee \cite{chatterjee2019rigorous} and Basu and Ganguly \cite{basu2018son}.
This is the planar limit of 't~Hooft \cite{tHooft:1973alw} in the regime where Osterwalder and Seiler proved
confinement and a mass gap \cite{osterwalder1978gauge}.

\exhead{Imported equation.} Theorem~3.4 of \cite{borga2024surface} (\href{https://arxiv.org/html/2411.11676v2\#S3.Thmtheorem4}{link}): there is
$\beta_{0}(d)>0$ such that, for $|\beta|\le\beta_{0}(d)$,
\begin{equation}\label{eq:bcs}
\phi(\ell)=\sum_{K:\mathcal{P}_{\Z^{d}}\to\mathbb{N}}\phi^{K}(\ell),\qquad
\phi^{K}(\ell)=\sum_{M\in\mathcal{NPM}(\ell,K)}\beta^{\operatorname{area}(M)}\,w_{\infty}(M),
\end{equation}
absolutely convergent, with $w_{\infty}(M)=\prod_{f\in BF(M)}(-1)^{\deg(f)/2-1}\mathrm{Cat}(\deg(f)/2-1)$ (Eq.~(3.1) there,
\href{https://arxiv.org/html/2411.11676v2\#S3.E1}{link}). Here $\beta$ is the inverse coupling of the Wilson action, $K$
assigns to each plaquette $p$ a number $K(p)$ of copies, $M$ runs over the planar maps bounded by $\ell$ whose
internal faces are sent to the plaquettes of $K$, $\operatorname{area}(M)=\sum_{p}K(p)$, and $BF(M)$ is the set of faces
of $M$ sent to single edges, each of even degree.

\exhead{In the Fisk measure.}
\begin{enumerate}
\item The surfaces are the maps $M$, discrete skeletons in the union $X$ of the plaquettes of $\Z^{d}$; as in
Section~\ref{sec:ex:lattice2} the Fisk measure enters as the dressing of each by one sheet. At large $N$ each is a
disk; surfaces with handles enter at finite $N$, each handle with a factor $N^{-2}$ \cite[Theorem~2.4]{borga2024surface}.
For $d\ge3$ the interiors
of the unit cubes are not in $X$, so a surface may pass over the faces of a cube $C$ but not through it, and surfaces
which differ by the boundary $\partial C$ cannot be deformed into one another in $X$: they lie in different wrapping
classes in the sense of Section~\ref{sec:compact}. These classes are an artefact of the lattice, not compactified
directions of the target. Each cube has the size of the lattice spacing, and as the spacing tends to zero the cubes
shrink to points and the classes merge into the single class of $\R^{d}$, the wraps becoming transverse deformations
of one sheet; that the sum over them then becomes the law of those deformations is not shown here.
\item A face of $BF(M)$ of degree $2j\ge4$ is a junction of $j$ surfaces along an edge, with the weight
$(-1)^{j-1}\mathrm{Cat}(j-1)$ of Section~\ref{sec:ex:lattice2}, the same integers in every dimension.
\item $T=-\ln\beta$, for $0<\beta\le\beta_{0}(d)$.
\item[4--7.] Write $n(\ell,K)$ for the signed number of maps using $K(p)$ copies of each plaquette, so that
\[
\phi(\ell)=\sum_{K}n(\ell,K)\,\mathfrak{E}_{|K|}(T),\qquad |K|=\sum_{p}K(p),
\]
a sum over skeletons, the set of plaquettes with $K(p)\ge1$, each dressed by one sheet.
\end{enumerate}

\exhead{The glueball.} The connected correlator of two plaquettes a distance $t$ apart decays as $e^{-mt}$ with
$m=-4\ln\beta+\dots$, Eq.~(104) of \cite{munster2000lattice} (\href{https://ar5iv.labs.arxiv.org/html/hep-lat/0012005\#S3.E104}{link}). In the Fisk
measure this is one sheet, $\mathfrak{E}_{4t}(T)$: the minimal surface joining the two plaquettes is the tube of four
plaquettes per unit length, a chain of unit cubes, which does not exist in two dimensions.

\exhead{How the two-dimensional picture generalises.} The terms of Equation~\eqref{eq:bcs} whose skeleton lies in a
set $X$ of plaquettes sum to $\mathcal{W}_{X}(\ell)$, the large $N$ loop expectation of the lattice theory which has the
plaquettes of $X$ and no others, since the surface sum is obtained by expanding the weight of each plaquette
separately \cite[Theorem~2.4]{borga2024surface}. The contribution of a skeleton is thus computed on the skeleton, and
three kinds of skeleton are computed in closed form. An \emph{embedded disk} is a set of plaquettes whose union is a
disk, and a \emph{cycle} a set whose union is a sphere, such as the boundary of a cube or of a box of cubes.

\begin{proposition}[Skeletons in $\Z^{d}$]\label{prop:skeld}
\begin{enumerate}
\item[(a)] \emph{Disks.} If $X$ is an embedded disk and $\ell$ a simple loop on it enclosing $a$ plaquettes, then for
every plaquette action and coupling $\mathcal{W}_{X}(\ell^{n})$ is the dressed sum of Equation~\eqref{eq:dressed} with
$a_{\ell}=a$, and its continuum limit is the interacting amplitude $\mathcal{W}_{g}(\ell^{n})$ of
Equation~\eqref{eq:string}, $g=-2\mathcal{T}$.
\item[(b)] \emph{Skeletons which touch.} If $X_{1}$ and $X_{2}$ have no plaquette in common and their common edges
contain no closed curve, then $\mathcal{W}_{X_{1}\cup X_{2}}(\ell)=\mathcal{W}_{X_{1}}(\ell)$ for every loop $\ell$ on $X_{1}$.
\item[(c)] \emph{Cycles.} If $C$ is a cycle and the simple loop $\ell$ divides it into disks $R_{1}$ and $R_{2}$, of $a_{1}$
and $a_{2}$ plaquettes and areas $\mathcal{A}_{1}$ and $\mathcal{A}_{2}$, the terms of $\mathcal{W}_{C}(\ell)$ in which
$R_{1}$ is covered once and $R_{2}$ twice are
\begin{equation}\label{eq:twolayers}
\Big[\binom{a_{2}}{2}+(a_{2}-1)\Big]\,\mathfrak{E}_{a_{1}+2a_{2}}(T)\qquad\text{and}\qquad
\Big[\frac{(g\mathcal{A}_{2})^{2}}{2}+g\mathcal{A}_{2}-1\Big]\,\mathfrak{E}_{\mathcal{A}_{1}+2\mathcal{A}_{2}}(\mathcal{T}),
\quad g=-2\mathcal{T},
\end{equation}
for the Wilson action and for the continuum theory on $C$, whose plaquette weight is the heat kernel; the second is
computed directly in the continuum, not as a limit of the first. The last term in each bracket comes from the two layers over
$R_{2}$ having opposite senses, and the others from their having the same sense.
\end{enumerate}
\end{proposition}
\begin{proof}

(a) While plaquettes of $X$ outside the enclosed region remain, one of them has an edge which lies in no other remaining
plaquette and is not on $\ell$, since otherwise those plaquettes would form a closed surface inside the disk $X$; integrating the matrix of that edge removes the plaquette, by the invariance of Haar measure. What is left
is the enclosed region, whose holonomy is the product of the independent holonomies of its plaquettes, as in two
dimensions, so Section~\ref{sec:ex:lattice2} applies unchanged. (b) The common edges form a forest, so the gauge can be
fixed to the identity on them, and no matrix then enters the weights of both $X_{1}$ and $X_{2}$. (c) The theory on $C$ is
lattice gauge theory on a sphere, so its loop expectation is a sum over a representation on $R_{1}$ and one on $R_{2}$
\cite{migdal1975recursion}. The terms in question have the defining representation, or its conjugate, on $R_{1}$, and on
$R_{2}$ its symmetric or antisymmetric square or the adjoint; their large $N$ limit, with the Casimirs of these
representations for the continuum theory \cite{migdal1975recursion} and the moments of traces of a Haar unitary for the
Wilson action \cite{diaconis1994eigenvalues,diaconis2001linear}, is Equation~\eqref{eq:twolayers}.
\end{proof}

For the terms of Equation~\eqref{eq:bcs} this says the following. An embedded disk bounded by $\ell$, each plaquette
taken once, has $n=1$; $n$ layers on a disk have the two-dimensional count of Equation~\eqref{eq:count}; every other
skeleton in a disk, a fold, has $n=0$, in every dimension; skeletons which only touch do not act on one another. The
first skeletons beyond disks are disks which pass through a cycle: if an embedded disk $X$ bounded by $\ell$ shares
with a cycle $C$ a disk $R$ and meets it nowhere else, peeling the plaquettes of $X$ outside $R$ as in (a) leaves the loop $\partial R$ on $C$, and
by (c) the skeleton with $X$ once and the $a$ plaquettes of $C$ outside $R$ twice has
\begin{equation}\label{eq:through}
n=\binom{a}{2}+(a-1).
\end{equation}
Read as in Section~\ref{sec:ex:lattice2}, the two layers around a cycle admit two pinches, with the coupling of
Equation~\eqref{eq:coupling} and the volume $\mathcal{A}_{2}^{2}/2$ of their positions, where in the plane they admit one;
the last term is a surface which passes around the cycle and returns, a fold that counts nothing in the plane and
counts here.

\exhead{The final form.} The disks above the flat region are its \emph{wraps}: the region leaves a plaquette and passes
over the other five faces of a cube on it, which raises the area by $4$, and more generally the \emph{lids}, the tube from
a planar loop $\ell$ of perimeter $P$ to its translate by $h\ge1$ units in one of the $2(d-2)$ transverse directions,
closed by the flat region of the translate. Each counts once, so the lids give
$\mathfrak{E}_{a}(T)\cdot2(d-2)\sum_{h\ge1}e^{-TPh}$: a minimal surface joined along its seam to a tube which carries the
whole excess $\Delta=Ph$, with the weight $e^{-T\Delta}$, the form of the excess factor of Equation~\eqref{eq:stitchlaw} on a
lattice of spacing $P$. Wraps and lids are transverse deformations of one sheet, with no saddle, and not
interactions; the interactions remain the pinches. In the amplitude of Section~\ref{sec:ex:lattice2} let a strand also
wrap, with a weight $\eta$ per unit area and one of $2(d-2)$ directions; a word with $k$ pinches and $r$ wraps has the
polytope of its $k+r$ positions, and
\begin{equation}\label{eq:stringd}
\mathcal{W}_{g,\eta}(\ell^{n})=\mathfrak{E}_{n\mathcal{A}}\big(\mathcal{T}-2(d-2)\eta\big)\sum_{k=0}^{n-1}G_{k}(n)\frac{(g\mathcal{A})^{k}}{k!}:
\end{equation}
the two-dimensional amplitude at a lower tension: the wraps renormalise the tension of the sheet and leave the
pinches as they were. On the lattice, with $a\to\infty$ and $T\to\infty$ at fixed $x=2(d-2)ae^{-4T}$, and assuming that
wraps of single strands at separated plaquettes leave the count $N_{na}(\ell^{n})$ of the gluings unchanged and that
everything else is negligible, the $\binom{a}{r}$ positions of $r$ wraps tend to the volume of that polytope and
\begin{equation}\label{eq:wraplimit}
\phi(\ell^{n})\simeq N_{na}(\ell^{n})\,\mathfrak{E}_{na}\big(T-2(d-2)e^{-4T}\big),
\end{equation}
with $N_{na}(\ell^{n})$ the integer of Equation~\eqref{eq:count}.

\exhead{Computational backing.} The coefficients $N_{A}(\ell)$ of $\phi(\ell)=\sum_{A}N_{A}(\ell)\beta^{A}$ follow from the
master loop equation at $N=\infty$ \cite[Section~3]{borga2024surface}, solved order by order. At $d=3$,
\begin{equation}\label{eq:series}
\begin{aligned}
\phi(1\times1)&=\beta+2\beta^{5}+10\beta^{9}+28\beta^{11}+O(\beta^{13}),\\
\phi(1\times2)&=\beta^{2}+4\beta^{6}+2\beta^{8}+18\beta^{10}+84\beta^{12}+O(\beta^{14}),\\
\phi(1\times3)&=\beta^{3}+6\beta^{7}+4\beta^{9}+32\beta^{11}+O(\beta^{13}),\\
\phi\big((1\times2)^{2}\big)&=-\beta^{4}-8\beta^{8}-72\beta^{12}+O(\beta^{14}),
\end{aligned}
\end{equation}
$(j\times k)^{n}$ being the $j\times k$ rectangle wound $n$ times. Every coefficient of the simple loops is a count of
embedded disks, $1,2,0,10$ at the excesses $0,4,6,8$ for $1\times1$, $1,6,4,32$ for $1\times3$ and $1,4,2,18,16$ at
$0,\dots,10$ for $1\times2$, except where disks pass through cycles: $28=2\cdot14$, the plaquette with the other five faces
of either cube on it covered twice, $a=5$ in Equation~\eqref{eq:through}; and $84=16+4\cdot14+4\cdot2+2\cdot2$. The
second level of the wound loop is the first order of Equation~\eqref{eq:wraplimit}, one wrap by one of the $n=2$ strands
at one of the $a=2$ plaquettes in one of $2$ directions, $-8=2\cdot2\cdot2\cdot(-1)$. Appendix~\ref{app:program} computes the individual counts $n(\ell,K)$ from the
master loop equation at fixed $K$ \cite[Theorem~3.6]{borga2024surface} alone, and they agree with
Proposition~\ref{prop:skeld} and Equation~\eqref{eq:through} in every case listed there.

\exhead{Status.} Equation~\eqref{eq:bcs} is exact at large $N$ for $|\beta|\le\beta_{0}(d)$, and
Proposition~\ref{prop:skeld} holds as stated. Its use for the terms of Equation~\eqref{eq:bcs} rests on the surface sum
for a set of plaquettes with separate couplings, which \cite{borga2024surface} states for one coupling on $\Z^{d}$; the
program of Appendix~\ref{app:program} checks the counts this gives. Equation~\eqref{eq:wraplimit} rests on the stated
assumption, and is taken at $T\to\infty$. The continuum limit is taken on one disk at a time; the sum over skeletons
below $T=-\ln\beta_{0}(d)$, where the plaquettes of $\Z^{d}$ are not free, and its limit $T\to0$ in lattice units are not
shown. The author regards them as a promising route to continuum models.

\subsection{Quenched minisuperspace hypersurfaces}\label{sec:ex:ansoldi}

\leavevmode
\exhead{Where it arises.} Ansoldi, Aurilia, Castro, and Spallucci extend the loop space propagator of
Equation~\eqref{eq:ansoldi} from strings to $p$ dimensional bodies, the world volumes of $(p-1)$-branes, by combining
the minisuperspace approximation of quantum cosmology with the quenching approximation of QCD \cite{Ansoldi_2001}.
Their propagator is the product of a centre of mass kernel and a volume kernel (Eq.~(4.14) there); this section
concerns the volume kernel. They describe the result as the motion of a particle in a space where ``points as well
as hypersurfaces are considered on the same footing''. This is the example with $p\ge3$.

\exhead{Imported equation.} The volume kernel in $\R^{n}$, Eq.~(3.16) of \cite{Ansoldi_2001} with their $p+1$
written $p$:
\[
K[\sigma;\Omega]=\Big(\frac{m}{i\pi\Omega}\Big)^{\theta}\exp\Big(\frac{im\,\sigma^{2}}{2\,p!\,\Omega}\Big),
\qquad\theta=\frac12\binom{n}{p}.
\]
Here $\sigma^{\mu_{1}\cdots\mu_{p}}=\int x^{\mu_{1}}dx^{\mu_{2}}\wedge\cdots\wedge dx^{\mu_{p}}$ over the boundary of the
world volume, which is the final brane and the initial one oppositely oriented (Eq.~(2.29) there), so that $\sigma$ is
the difference of their shadows as $b^{\mu\nu}$ is in Equation~\eqref{eq:stokes};
$\sigma^{2}=\sigma^{\mu_{1}\cdots\mu_{p}}\sigma_{\mu_{1}\cdots\mu_{p}}$; $\Omega$ is the areal time (Eq.~(2.30)
there); and $m$ is the $p$-tension. It enters their quenched minisuperspace propagator, Eq.~(4.13) there, with
$\Omega$ a constant multiple of the proper time. At $p=2$, $n=3$ it is the integrand of
Equation~\eqref{eq:ansoldi} without the factor $e^{-im^{2}W/2}$, up to a constant, with $\sigma^{2}=b$ and $m$ in the
place of $m^{2}$; the exponent $\frac32$ there is the count $\frac12\binom32$.

\exhead{In the Fisk measure.}
\begin{enumerate}
\item The bodies are $p$ dimensional and span the initial and final branes; the kernel sees these only through
$\sigma$.
\item There is one class. Its scale is the extremal volume $\mu_{\min}$, the least $p$-volume of a body spanning the
two branes, as in Proposition~\ref{hyp:fisk}; this is the scale carried by the construction of
\cite{odwyer2026extendedbodypropagators} (Section~1.1 there). The kernel carries instead the shadow volume
$\alpha=(\sigma^{2}/p!)^{1/2}\le\mu_{\min}$, with equality when the extremal body is flat (see \emph{Shadows} below).
\item With $E$ conjugate to $\Omega$ (Eq.~(3.22) there), $G_{p}(E)=\int_{0}^{\infty}d\Omega\,e^{-iE\Omega}K[\sigma;\Omega]$,
and Equation~\eqref{eq:ansoldi} is, up to a constant, $G_{2}$ at $n=3$, $E=m/2$. The variable conjugate to volume is
$\kappa=\sqrt{2Em}$, in the role of $m^{2}$ in Equation~\eqref{eq:thm1}.
\item $w=1$.
\item[5--7.] Rotating $\Omega=-is$ as for Equation~\eqref{eq:thm1}, and using the identity of
Section~\ref{sec:higher} with $2\gamma-1=2\theta$,
\begin{equation}\label{eq:ansoldip}
G_{p}(E)=\frac{-2i\,m\,\kappa^{\theta-1}}{\pi^{\theta}\alpha^{\theta-1}}K_{\theta-1}(\kappa\alpha)
=\frac{-i\,2^{\theta}\,\Gamma(\theta-\frac12)\,m}{\pi^{\theta+\frac12}\,\kappa\,\alpha^{2\theta-1}}\int_{0}^{\infty}
f^{(\theta+\frac12)}_{\alpha}(V)\sin(\kappa V)\,dV .
\end{equation}
\end{enumerate}
The volume kernel is therefore, up to normalisation, one sheet $\mathfrak{E}^{(\gamma)}_{\alpha}(\kappa)$ with
$\gamma=\theta+\frac12$, equivalently the point propagator $G^{(2\theta)}(\kappa,\alpha)$ in $\binom{n}{p}$
dimensions. This is the reading Remark~14 of \cite{odwyer2026extendedbodypropagators} gives at $p=2$: the
construction compresses the boundary to its array of signed shadows, so that it is a worldline propagator between
points of the space of shadows, here at Euclidean distance $\alpha$. It is also the particle of the quotation
above.

For a hypersurface, $p=n-1$, the count is $\binom{n}{n-1}=n$ and $\gamma=\frac{p+2}{2}$. This is the law of
Section~\ref{sec:triangle} in $\R^{D}$ at $D=p+2$. When the boundary datum fixes a $(p-1)$-face $F$ of a simplex and
leaves one arm free, the Gram determinant of Section~\ref{sec:dictionary} is $|F|h/p$, with $|F|$ the $(p-1)$-volume
of $F$ and $h$ the distance of the free vertex from the span of $F$. It is linear in the transverse excursion of the
arm, as the area of the triangle is, so its law is $f^{(D/2)}_{\mu_{\min}}$, and $p$ enters only through the scale. At $D=p+2$ the
complement of $F$ is three dimensional for every $p$, as the complement of the fixed side is at $D=4$, so each row of
\[
\begin{array}{ccccl}
p & n & \theta & \gamma=\frac{D}{2} & \mathfrak{E}^{(\gamma)}_{\mu_{\min}}(\kappa),\ x=\mu_{\min}\kappa\\
\hline
2 & 3 & \frac32 & 2 & e^{-x}\\[2pt]
3 & 4 & 2 & \frac52 & \frac{2}{\pi}\,xK_{1}(x)\\[2pt]
4 & 5 & \frac52 & 3 & \frac12(1+x)e^{-x}
\end{array}
\]
is the sheet of the measure in $\R^{p+2}$, and equals the kernel on the flat sector, $\alpha=\mu_{\min}$, as
Equation~\eqref{eq:thm1} does in $\R^{4}$. At $p=3$ the volume law is
$f^{(5/2)}_{\mu_{\min}}(V)=3\mu_{\min}^{3}V(\mu_{\min}^{2}+V^{2})^{-5/2}$.

\exhead{Shadows.} Remark~14 of \cite{odwyer2026extendedbodypropagators} compares the two boundary data at $p=2$.
That of \cite{Ansoldi_1996} is the difference of shadow areas; that of the measure is the pair of contours itself.
Each theory records its datum through the smallest area compatible with it: for the loop space this is a flat patch,
of area $\sqrt{b/2}$ by the equality case of Proposition~\ref{prop:signedbound}; for the measure it is the area
$\mu_{\min}$ of the Plateau solution; and the two coincide when the extremal surface is flat. The loop space is the coarser, seeing only the shadow: for two coaxial circles every
interpolating surface has $b=0$, while the catenoid has area growing with their separation.

The same holds for $p$ dimensional bodies, with one difference in middle codimension. The proof of
Proposition~\ref{prop:signedbound} (Proposition~26 of \cite{odwyer2026extendedbodypropagators}), with $\tau$ the unit
tangent $p$-vector of a body $K$, so that $\sigma=\int_{K}\tau\,d\mathcal{H}^{p}$, gives $\alpha\le\mu(K)$, with
equality if and only if $K$ is flat and consistently oriented. A flat body casts a simple shadow
$v_{1}\wedge\cdots\wedge v_{p}$. The simple shadows form a cone of dimension $p(n-p)+1$ in the space of all shadows,
of dimension $\binom{n}{p}$, and the two agree only for $p=1$ and $p=n-1$. For a hypersurface every $\sigma$ is dual
to a vector, hence simple, so every shadow is cast by a flat body of volume $\alpha$; the Gaussian of
$K[\sigma;\Omega]$, which depends on $\sigma$ only through $\alpha$, then weighs each shadow by the least volume
compatible with it, as at $p=2$, $n=3$. For $2\le p\le n-2$ there are more shadows than flat bodies, and the
Gaussian weighs each by $\alpha$ as though it were flat. In $\R^{4}$ the shadow
$\sigma=\lambda_{1}e_{1}\wedge e_{2}+\lambda_{2}e_{3}\wedge e_{4}$, $\lambda_{1},\lambda_{2}>0$, violates the Pl\"ucker
relation $\sigma^{12}\sigma^{34}-\sigma^{13}\sigma^{24}+\sigma^{14}\sigma^{23}=0$ of simple bivectors, and has
$\alpha=(\lambda_{1}^{2}+\lambda_{2}^{2})^{1/2}$. The form $\phi=dx^{1}\wedge dx^{2}+dx^{3}\wedge dx^{4}$ is
$\phi(u,v)=\langle Ju,v\rangle$ for the complex structure with $Je_{1}=e_{2}$, $Je_{3}=e_{4}$, so $\phi(\tau)\le1$ for
every unit simple $\tau$, and every surface $K$ with shadow $\sigma$ has
\[
\mu(K)=\int_{K}|\tau|\,d\mathcal{H}^{2}\ \ge\ \int_{K}\phi(\tau)\,d\mathcal{H}^{2}=\lambda_{1}+\lambda_{2}>\alpha,
\]
with equality for two flat disks in the two coordinate planes. For the coaxial circles $\alpha=0$ is the least area
compatible with the shadow but not with the contours; here $\alpha$ is not even the least area compatible with the
shadow. This section is therefore confined to hypersurfaces.

\exhead{Status.} Equation~\eqref{eq:ansoldip} is exact for every $p$, $n$ and $E>0$. It agrees with the law of
Section~\ref{sec:triangle} for hypersurfaces at $D=p+2$, and there, as at $p=2$, with the measure when the extremal
body is flat; for $p\ge3$ this rests on reading the free arm in a two plane, as Section~\ref{sec:triangle} does, and
on the scale $\mu_{\min}$ of Proposition~\ref{hyp:fisk}, proved at $p=2$. The
centre of mass kernel of \cite{Ansoldi_2001} is a separate factor and is not matched.
\subsection{Remarks}\label{sec:ex:remarks}

\exhead{Closed surfaces.} Sections~\ref{sec:ex:conifold}--\ref{sec:ex:elliptic} are closed surface
(vacuum) amplitudes rather than boundary to boundary propagators, and Section~\ref{sec:ex:selberg} is a trace over the hyperboloid model of \cite{odwyer2023geometric}. The reduction to $\mu_{\min}$ in
Section~\ref{sec:reduction} is made for surfaces with boundary in $\R^{d}$. In these examples
Definition~\ref{def:classconc} is therefore an assumption.

\section{Conclusion: Minimal Surfaces, Spectra, and the Mass Gap}\label{sec:discussion}

This paper has shown three things. First, the Polyakov heuristic of Equation~\eqref{eq:polyakov}, carried by
the Fisk law and read with the orientation convention of Definition~\ref{def:odd}, returns, up to the
normalisation of Equation~\eqref{eq:thm1}, the Euclidean weight $e^{-T\mu_{\min}}$ of a single sheet of least
area (Proposition~\ref{prop:sheet}). Second, when the surfaces fall into several classes, fixed by their topology and by how
they wrap the compactified directions of the target, the same heuristic becomes a weighted sum of such sheets,
one for each class, each carried by the minimal surface of its class, under the hypothesis of Definition~\ref{def:classconc} (Theorem~\ref{thm:mixture}). Third, that
sum is exact for every theory of Section~\ref{sec:examples}. Among these is $SU(N)$ and $U(N)$ Yang--Mills
theory: in two dimensions at large $N$, on the lattice at every coupling and in its continuum limit
(Section~\ref{sec:ex:lattice2}), and in every dimension at large $N$ and strong coupling, where
the Wilson loop expectation is a sum over discrete skeletons of plaquettes bounded by the loop, each dressed by one
sheet (Section~\ref{sec:ex:latticed}). This section records what that structure implies for the spectrum,
what is open in the entropic regime, and how it bears on the Yang--Mills existence and mass gap problem
\cite{jaffe2006quantum}.

\subsection{The spectrum of a sum over minimal surfaces}\label{sec:spectrum}

Suppose that the minimal areas of the wrapped classes are commensurate, and let $A_{0}$ be the largest
number of which every $\mu_{a}$ is an integer multiple: the largest common period, or greatest common
divisor, of the extremal surfaces of the compactified space. Collecting classes of equal area,
\begin{equation}\label{eq:periodic}
G(T)=\sum_{a}w_{a}e^{-\mu_{a}T}=\sum_{n\ge1}W_{n}e^{-nA_{0}T},\qquad W_{n}=\sum_{\mu_{a}=nA_{0}}w_{a},
\end{equation}
which is invariant under $T\mapsto T+2\pi i/A_{0}$. Its singularities in the complex $T$ plane therefore
repeat along the imaginary direction with period $2\pi/A_{0}$. Here $T$ is the variable conjugate to area,
a tension, which Section~\ref{sec:fisklaw} relates to a squared mass by $m^{2}=sT$. In the simplest case, a
single tower of wrapped surfaces with $W_{n}=1$, one has $G(T)=1/(e^{A_{0}T}-1)$, whose singularities are
simple poles at $T=2\pi ik/A_{0}$ for $k\in\Z$: lines spaced by $2\pi/A_{0}$, the nearest nonzero one
fixed by the inverse of the largest common period. The larger the period, the lighter the lightest state. This is the extended body counterpart of the
conjecture of \cite{odwyer2023geometric} for the one dimensional propagator on a hyperbolic quotient, in which
each mass $m_{i}$ satisfies $\alpha_{i}m_{i}\in4\pi\mathbb{N}$ for a spacing $\alpha_{i}$ of the deck orbits. By
Equation~\eqref{eq:mellin}, the variable conjugate to the mass in that construction is the index
$L=-\log(1-t_{0})$ of the leaves, so the spacings are to be measured in $L$, where the light cone thresholds of the
closed paths in the class of $\gamma_{0}^{k}$ sit at the lengths $k\ell_{0}$, rather than in proper time.
The weights can move the nearest singularity. Exponentially growing weights move it onto the real axis, as
below. Arithmetic weights such as the $\sigma_{1}(n)/n$ of Section~\ref{sec:ex:elliptic} place singularities
at $2\pi ik/(nA_{0})$ for every $n$, which are dense on the imaginary axis, so that the flat torus is
gapless in this reading. For incommensurate or continuous families of minimal areas no period exists at
all.

There is also a direct reading. If the minimal area joining two operators grows with their Euclidean
separation $t$ as $\mu(t)=Pt+O(1)$, where $P$ is the least cross-section of the wrapped or connecting
surface, then each class decays in $t$ at the rate $TP$. Examples are the circumference of a compact
direction, which gives the flux tube energy of two dimensional Yang--Mills theory on a cylinder, and the
perimeter $4$ of the plaquette tube of Section~\ref{sec:ex:latticed}, which gives the strong coupling
glueball mass $4T$.

Entropy shifts both readings. If $W_{n}=e^{snA_{0}}$ in Equation~\eqref{eq:periodic}, then
\[
G(T)=\frac{1}{e^{(T-s)A_{0}}-1}\quad(T>s),\qquad
G(T)=-1-\sum_{n\ge1}e^{-nA_{0}(s-T)}\quad(T<s),
\]
the second form being the same function continued past the threshold. Apart from the constant, it is
again a sum over the same areas $nA_{0}$, now with weights $-1$ and effective tension $s-T$. Its poles sit
at $T=s+2\pi ik/A_{0}$: the largest common period sets the spacing, and the entropy sets the offset. A
physical instance is the closed bosonic string winding once around a Euclidean time circle of circumference
$\beta$, whose mass is $m_{w}^{2}=(T\beta)^{2}-8\pi T$ with $T=1/(2\pi\alpha')$. The first term is the
wrapped area per unit length; the second carries the Hagedorn growth of the number of states. The winding
mode becomes massless at $\beta_{H}=4\pi\sqrt{\alpha'}$ \cite{atick1988hagedorn}.

\subsection{The entropic regime}\label{sec:entropic}

The exact examples hold at high tension, in the sense that the sum over classes converges and, where a
measure is involved, concentrates near the minimal surfaces. The measure of Definition~\ref{def:measure}
is nonetheless defined at every tension. The question is whether the form of a sum over minimal surfaces
continues into the entropic regime, and whether it does so uniquely.

\emph{Uniqueness.} If the dependence of the arm law on $T$ is analytic, or more generally lies in a
quasi-analytic class, then the measure's values in the high-tension regime determine it everywhere. If the
theory's amplitude is analytic on the same connected domain, the two agree everywhere by the identity
theorem. At finite volume and finite $N$ this is available. The lattice partition function is an integral of
an entire function of $\beta$ over a compact group, so it is entire in $\beta$ and positive on the real
axis, and Wilson loop expectations are real analytic in $\beta$. Agreement at small $\beta$ would then
propagate to every $\beta$. Phase transitions arise only in the infinite volume or large $N$ limit, and there
the two dimensional case of Section~\ref{sec:ex:lattice2} is instructive. Continuing $e^{-T\mu_{\min}}$ with
$T=-\ln\beta$ past the Gross--Witten point gives the wrong answer, yet the true answer is still a single sheet
at $\mu_{\min}$, with a different $T(\beta)$. The form persists while the map from the coupling to the
tension acquires a non-analyticity. Whether the extension of the measure from the high-tension regime is unique has not been established.

\emph{The decorrelated arm law.} Section~\ref{sec:triangle} and \cite{odwyer2026extendedbodypropagators} identify
what changes in the entropic regime: the arms decorrelate, the face area becomes quadratic in the
excursion, and the dimensional scaling of the tail halves. That change can be followed exactly. If the
excursion has the arm law of Section~\ref{sec:triangle}, with density proportional
to $(1+\beta|\vec{w}|^{2})^{-d/2}$ in the plane, and the face area is $|\vW|^{2}/2$, then the face area has density proportional to $(1+2\beta A)^{-d/2}$, an $F(2,d-2)$ law after
rescaling, with survival index $\frac{d-2}{2}$. At $d=4$ this is $\alpha/(\alpha+A)^{2}$ with
$\alpha=1/(2\beta)$, the log-logistic law of shape $1$, where the Fisk law has shape $2$. Its density is
positive at $A=0$, so its sine transform decays only as $1/T$. The area of the whole surface is a sum over
many faces. For $d<4$ the tail index is less than one, and if the faces are independent the generalised
central limit theorem makes that sum tend to a one sided stable law, whose density vanishes at $A=0$ faster
than any power. At $d=3$ it is the L\'evy law $\sqrt{c/2\pi}\,A^{-3/2}e^{-c/2A}$, whose sine transform is
$e^{-\sqrt{cT}}\sin\sqrt{cT}$ and whose Laplace transform is $e^{-\sqrt{2cT}}$. At $d=4$ the tail index is exactly one, the borderline case, which this
computation does not cover.

\emph{The minimal area in the Laplace representation.} Equation~\eqref{eq:conc} writes the propagator as a
Laplace transform of the measure of surfaces of area $A$. That measure is carried by actual surfaces, every
one of which has $\mu(K)\ge\mu_{\min}$ in the limit of fine resolution, so its area law is supported on
$[\mu_{\min},\infty)$. Writing $\mu(K)=\mu_{\min}+X$ with $X\ge0$,
\begin{equation}\label{eq:excess}
K_{l^{*}_{2}}(\sigma_{i},\sigma_{j})=e^{-T\mu_{\min}}\,\mathbb{E}\big[e^{-TX}\big],\qquad
0<\mathbb{E}\big[e^{-TX}\big]\le1,
\end{equation}
up to the total mass, whatever the law of the excess $X$; for the L\'evy excess at $d=3$ the second factor
is $e^{-\sqrt{2cT}}$. This is a second route to the weight $e^{-T\mu_{\min}}$, distinct from that of
Proposition~\ref{prop:sheet}: there the Fisk law places mass below $\mu_{\min}$, which is its median, and the
weight comes from the poles of the law; here it comes from the support bound and survives any change in the
law of the excess, including decorrelation, which can only add decay. The two routes are the two branches of
Remark~\ref{rem:quench}. For the sums of Section~\ref{sec:examples} the
Laplace route gives $\sum_{a}w_{a}e^{-T\mu_{a}}\Phi_{a}(T)$, with $\Phi_{a}$ the Laplace transform of the
excess of class $a$. It uses two conditions: that the entropic propagator is a Laplace transform in the area,
as in Equation~\eqref{eq:conc} and in the one dimensional theory, and that each class law stays normalised,
so that the entropy sits in the excess and not in the class weights.

\subsection{Toward the Yang--Mills mass gap}\label{sec:clay}

This paper does not solve the problem posed in \cite{jaffe2006quantum}; it suggests a new, and
geometric, approach to it. The approach is the following. Yang--Mills theory is to
be represented as a well defined measure on surfaces, whose Wilson loop expectations are sums over minimal
surfaces in the high-tension regime (Section~\ref{sec:ex:latticed}) and which remains defined in the entropic
regime, where the continuum limit lives. Section~\ref{sec:examples} shows that
several solved gauge theories have amplitudes of this form, in the sense of Theorem~\ref{thm:mixture}. The weights of each Fisk measure in Section~\ref{sec:examples} are initially read from the exact answer rather than derived from the measure, but they follow what one would expect from the high-tension heuristic picture for the measure devised in \cite{odwyer2026extendedbodypropagators}. The mass gap then becomes a statement about
that measure: the smallest mass is fixed by the extremal surfaces of the relevant compactified space, shifted by
entropy as in Section~\ref{sec:spectrum}, and the proposal is that it is positive exactly when the
effective tension which survives the entropy is positive. In the entropic regime the measure is well defined, but the extension
from the high-tension regime has not yet been shown to be unique.

As a final comment about this formalism, one ought to note that it ought to provide, as the transform of a genuine positive path measure, the reflection positivity of Osterwalder and Schrader \cite{osterwalder1973axioms}; this is not shown here. The author does not assert that the step to a natural language proof of the Clay problem from this work is immediate, though he believes it provides a more intuitive framework for the development of further research in this vein.

\section{Statements}

\subsection*{Conflict of Interest}
The author declares that there is no conflict of interest.

\subsection*{Funding Information}
This research did not receive any specific grant from funding agencies in the public, commercial, or not-for-profit sectors.

\subsection*{Ethics Statement}
Not applicable. This work involved no human participants, animal subjects, or data requiring ethical approval.

\subsection*{AI Disclosure Statement}
AI was used in the preparation of this document, in the manner described in the Provenance subsection of the Introduction. AI was also used in proofreading and clarification.

\subsection*{Data Availability}
No external data sets were used.

\appendix
\section{A program for the counts \texorpdfstring{$n(\ell,K)$}{n(l,K)}}\label{app:program}

The count $n(\ell,K)$ of Section~\ref{sec:ex:latticed} is the signed number of maps of Equation~\eqref{eq:bcs}
bounded by the loop $\ell$ which use $K(p)$ copies of each plaquette $p$, in either orientation. It is determined by
the master loop equation at fixed $K$, Theorem~3.6 of \cite{borga2024surface}, summed over the two orientations of
each plaquette. For a loop $\ell=e\pi$ with first edge $e$, write each plaquette $p$ through $e$ as the loop
$p=es_{p}$ which begins with $e$, $\ell p$ for $\ell$ followed by $p$, and $s_{p}^{-1}\pi$ for $\ell$ with $e$ replaced by
the other three sides of $p$; the first two sums are over the further occurrences in $\ell$ of $e$ and of its reverse
$e^{-1}$. Then
\begin{equation}\label{eq:mleK}
\begin{split}
n(\ell,K)={}&-\sum_{\ell=e\pi_{1}e\pi_{2}}\sum_{K_{1}+K_{2}=K}n(e\pi_{1},K_{1})\,n(e\pi_{2},K_{2})
+\sum_{\ell=e\pi_{1}e^{-1}\pi_{2}}\sum_{K_{1}+K_{2}=K}n(\pi_{1},K_{1})\,n(\pi_{2},K_{2})\\
&+\sum_{p\ni e,\ K(p)\ge1}\Big(n\big(s_{p}^{-1}\pi,K-p\big)-n\big(\ell p,K-p\big)\Big),
\end{split}
\end{equation}
where $K-p$ is $K$ with one copy of $p$ removed. For the empty loop $n$ is $1$ if $K$ is empty and $0$ otherwise;
$n(\ell,K)=0$ for a loop $\ell$ when $K$ is empty; and $n$ is unchanged when a backtrack is removed from a loop. Every
term on the right has fewer plaquettes, or the same plaquettes divided between two shorter loops, so
Equation~\eqref{eq:mleK} determines $n(\ell,K)$. Summed over the $K$ with $|K|=A$ it gives the coefficients $N_{A}(\ell)$
of Equation~\eqref{eq:series}.

The program below, in Python, evaluates Equation~\eqref{eq:mleK} for loops and plaquettes of $\Z^{3}$. A loop is
given by a starting vertex and its steps $\pm1,\pm2,\pm3$ along the three axes, a plaquette by its corner of least
coordinates and its plane, and $K$ by the list of its plaquettes with repetition. The program uses
Equation~\eqref{eq:mleK} and nothing else: neither the theory on a set of plaquettes nor the propositions of
Section~\ref{sec:ex:latticed} enter it. Its output is compared here with the values which those propositions
give. The cube is the unit cube at the origin, $p$ its bottom face, $\ell$ the loop around $p$, and the wrap of $p$
the other five faces of the cube; a flap is a plaquette attached along one edge; $a_{1}|a_{2}$ denotes a loop on the cube with $a_{1}$ faces on one side, covered
once, and $a_{2}$ on the other, covered twice; the box is that of two cubes on the $1\times2$ loop, and the box disk
its eight faces other than the two enclosed plaquettes.
\begin{center}
\footnotesize
\renewcommand{\arraystretch}{1.15}
\begin{tabular}{@{}lrrrl@{}}
\hline
plaquettes $K$; loop & $|K|$ & $n(\ell,K)$ & value & given by\\
\hline
$p$; $\ell$ & $1$ & $1$ & $1$ & Proposition~\ref{prop:skeld}(a)\\
the wrap of $p$, its other five faces; $\ell$ & $5$ & $1$ & $1$ & Proposition~\ref{prop:skeld}(a)\\
the box disk; the $1\times2$ loop & $8$ & $1$ & $1$ & Proposition~\ref{prop:skeld}(a)\\
$p$, and a flap twice; $\ell$ & $3$ & $0$ & $0$ & Proposition~\ref{prop:skeld}(a)\\
the wrap, and a flap twice; $\ell$ & $7$ & $0$ & $0$ & Proposition~\ref{prop:skeld}(a)\\
the wrap twice; $\ell^{2}$ & $10$ & $-4$ & $-4$ & Equation~\eqref{eq:count}, $a=5$\\
the wrap three times; $\ell^{3}$ & $15$ & $26$ & $26$ & Equation~\eqref{eq:count}, $a=5$\\
two adjacent faces twice; their boundary wound twice & $4$ & $-1$ & $-1$ & Equation~\eqref{eq:count}, $a=2$\\
$p$, and a cube meeting it along one edge; $\ell$ & $7$ & $0$ & $0$ & Proposition~\ref{prop:skeld}(b)\\
the wrap, and a cube meeting it along one edge; $\ell$ & $11$ & $0$ & $0$ & Proposition~\ref{prop:skeld}(b)\\
$1|5$: $p$ once, the wrap twice; $\ell$ & $11$ & $14$ & $\binom52+4$ & Proposition~\ref{prop:skeld}(c)\\
$5|1$: the wrap once, $p$ twice; $\ell$ & $7$ & $0$ & $\binom12+0$ & Proposition~\ref{prop:skeld}(c)\\
$2|4$ & $10$ & $9$ & $\binom42+3$ & Proposition~\ref{prop:skeld}(c)\\
$4|2$ & $8$ & $2$ & $\binom22+1$ & Proposition~\ref{prop:skeld}(c)\\
$3|3$ & $9$ & $5$ & $\binom32+2$ & Proposition~\ref{prop:skeld}(c)\\
flat disk once, the wrap of $p$ twice; $1\times2$ loop & $12$ & $14$ & $\binom52+4$ & Equation~\eqref{eq:through}\\
box disk once, $p$ and the middle wall twice; $1\times2$ loop & $12$ & $2$ & $\binom22+1$ & Equation~\eqref{eq:through}\\
box disk once, both enclosed plaquettes twice; $1\times2$ loop & $12$ & $2$ & $\binom22+1$ & Equation~\eqref{eq:through}\\
\hline
\end{tabular}
\end{center}
With the orientations kept apart, the $14$ of the row $1|5$ divides into $10$ for two layers of the same sense and
$4$ for two layers of opposite senses, as in Equation~\eqref{eq:twolayers}.

\begin{Verbatim}[fontsize=\scriptsize]
# n(l,K): the signed number of maps of the surface sum bounded by the loop l whose internal faces
# are K(p) copies of each plaquette p, in either orientation.  It is computed from the master loop
# equation at fixed K (Theorem 3.6 of Borga, Cao and Shogren-Knaak) applied at the first edge e of l:
#   n(l,K) = - sum over later passages through e      sum_{K1+K2=K} n(e A,K1) n(e B,K2)   [l = e A e B]
#            + sum over later passages through e^-1   sum_{K1+K2=K} n(A,K1)   n(B,K2)     [l = e A e^-1 B]
#            + sum over the plaquettes p of K through e   n(l with e replaced by the other three
#              sides of p, K-p) - n(l followed by p, K-p),
# with n(empty loop,K) = 1 if K is empty and 0 otherwise, and n(l,empty) = 0 for a loop l.
import sys
from functools import lru_cache
from itertools import product
sys.setrecursionlimit(100000)

def move(v, s):                        # from the vertex v along the step s = +-1, +-2, +-3
    w = list(v); w[abs(s) - 1] += 1 if s > 0 else -1
    return tuple(w)

def canon(v, steps):                   # remove backtracks, then fix the starting point
    out = []
    for s in steps:
        if out and out[-1] == -s: out.pop()
        else: out.append(s)
    while len(out) >= 2 and out[0] == -out[-1]:
        v = move(v, out[0]); out = out[1:-1]
    if not out: return None
    best = None
    for i in range(len(out)):
        cand = (v, tuple(out[i:] + out[:i]))
        if best is None or cand < best: best = cand
        v = move(v, out[i])
    return best

def plaquette(v, e, nu):               # the plaquette at v spanned by the steps e and nu
    corners = [v, move(v, e), move(v, nu), move(move(v, e), nu)]
    return (min(corners), tuple(sorted((abs(e), abs(nu)))))

def splittings(K):                     # all K1 + K2 = K
    items = sorted(set(K)); mult = [K.count(p) for p in items]
    for c in product(*[range(m + 1) for m in mult]):
        yield (tuple(p for p, k in zip(items, c) for _ in range(k)),
               tuple(p for p, k, m in zip(items, c, mult) for _ in range(m - k)))

@lru_cache(maxsize=None)
def n(loop, K):
    if loop is None: return 1 if not K else 0
    if not K: return 0
    v, C = loop; e = C[0]; total = 0
    at = [v]
    for s in C: at.append(move(at[-1], s))
    for i in range(1, len(C)):
        if C[i] == e and at[i] == v:               # l = e A e B
            l1, l2 = canon(v, (e,) + C[1:i]), canon(v, (e,) + C[i+1:])
            for K1, K2 in splittings(K):
                x = n(l1, K1)
                if x: total -= x * n(l2, K2)
        elif C[i] == -e and at[i+1] == v:          # l = e A e^-1 B
            l1, l2 = canon(move(v, e), C[1:i]), canon(v, C[i+1:])
            for K1, K2 in splittings(K):
                x = n(l1, K1)
                if x: total += x * n(l2, K2)
    for axis in (1, 2, 3):
        if axis == abs(e): continue
        for nu in (axis, -axis):
            p = plaquette(v, e, nu)
            if p in K:
                rest = list(K); rest.remove(p); rest = tuple(rest)
                total += n(canon(v, (nu, e, -nu) + C[1:]), rest)
                total -= n(canon(v, C + (e, nu, -e, -nu)), rest)
    return total

def count(steps, K, start=(0, 0, 0)):
    return n(canon(start, tuple(steps)), tuple(sorted(K)))

# ---- plaquettes of the unit cubes at the origin ------------------------------------------------
H, WX, WY = (1, 2), (1, 3), (2, 3)     # horizontal; wall along x; wall along y
def cube(x, y, z):
    return {'bottom': ((x, y, z), H), 'top': ((x, y, z+1), H), 'front': ((x, y, z), WX),
            'back': ((x, y+1, z), WX), 'left': ((x, y, z), WY), 'right': ((x+1, y, z), WY)}
c = cube(0, 0, 0); p = c['bottom']
def faces(*names): return [c[k] for k in names]
others = faces('top', 'front', 'back', 'left', 'right')                    # the wrap of p
square = [1, 2, -1, -2]                                                    # the loop around p
hexagon = [2, 1, -2, 3, -1, -3]                                            # around bottom + front
strip = [1, 3, 2, -3, -1, 3, -2, -3]                                       # around left+bottom+right
rect = [1, 1, 2, -1, -1, -2]                                               # the 1 x 2 loop
p2 = ((1, 0, 0), H); wall = c['right']                                     # second plaquette; middle wall
box = [c['top'], ((1, 0, 1), H), c['front'], ((1, 0, 0), WX), c['back'], ((1, 1, 0), WX),
       c['left'], ((2, 0, 0), WY)]                                         # box over p and p2, without them
beside = list(cube(0, -1, 0).values())                                     # cube meeting p along one edge

checks = [                                       # name, loop, K, value given by the propositions
 ('disk: the plaquette',                               square,    [p],                             1),
 ('disk: the wrap of the plaquette',                   square,    others,                          1),
 ('disk: over the box on the 1x2 loop',                rect,      box,                             1),
 ('fold: plaquette, and a flap twice',                 square,    [p] + 2*faces('front'),          0),
 ('fold: wrap, and a flap twice',                      square,    others + 2*[((0, 0, 1), WX)],    0),
 ('wrap, loop wound twice',                            2*square,  2*others,                       -4),
 ('wrap, loop wound three times',                      3*square,  3*others,                       26),
 ('bottom + front, loop wound twice',                  2*hexagon, 2*faces('bottom', 'front'),     -1),
 ('touching: plaquette and a cube, along one edge',    square,    [p] + beside,                    0),
 ('touching: wrap and a cube, along one edge',         square,    others + list(cube(1, 0, 1).values()), 0),
 ('cycle 1|5: plaquette once, other five twice',       square,    [p] + 2*others,                 14),
 ('cycle 5|1: other five once, plaquette twice',       square,    others + 2*[p],                  0),
 ('cycle 2|4: bottom + front once, other four twice',  hexagon,   faces('bottom', 'front')
                                                                  + 2*faces('top', 'back', 'left', 'right'), 9),
 ('cycle 4|2: bottom + front twice, other four once',  hexagon,   faces('top', 'back', 'left', 'right')
                                                                  + 2*faces('bottom', 'front'),    2),
 ('cycle 3|3: left + bottom + right once, rest twice', strip,     faces('left', 'bottom', 'right')
                                                                  + 2*faces('top', 'front', 'back'), 5),
 ('1x2 loop: flat disk, cube on one plaquette twice',  rect,      [p, p2] + 2*others,             14),
 ('1x2 loop: box disk, p and the middle wall twice',   rect,      box + 2*[p, wall],               2),
 ('1x2 loop: box disk, both plaquettes twice',         rect,      box + 2*[p, p2],                 2),
]
if __name__ == '__main__':
    for name, loop, K, value in checks:
        print(f'{name:52s} |K| = {len(K):2d}   n = {count(loop, K):3d}   propositions: {value:3d}')
\end{Verbatim}

\bibliographystyle{amsplain}
\bibliography{ri}

\end{document}